\documentclass[aps,twocolumn,showpacs,preprintnumbers,nofootinbib,prd,10pt,superscriptaddress, floatfix]{revtex4-1}

\makeatletter
\def\l@subsubsection#1#2{}
\def\l@subsubsubsection#1#2{}
\makeatother

\usepackage{graphicx,amssymb,amsmath,amsthm,amsfonts,epsfig,epsf,fixmath}
\usepackage{comment}
\usepackage[dvipsnames]{xcolor}
\usepackage{mathrsfs}
\usepackage{epstopdf}
\usepackage{aas_macros}
\usepackage{dcolumn}
\usepackage{latexsym}
\usepackage{rotating}
\def\arraystretch{1.25}
\usepackage{enumerate}
\usepackage{tensor,multirow}
\usepackage{url}
\usepackage[unicode]{hyperref}
\hypersetup{colorlinks=true, citecolor=MidnightBlue,
            linkcolor=MidnightBlue, urlcolor=MidnightBlue, linktocpage=true}
            
\usepackage{tikz}
\usepackage{orcidlink}

\usepackage{booktabs}

\newcommand{\ba}{\begin{align}}
\newcommand{\ea}{\end{align}}

\newcommand{\GSSI}{Gran Sasso Science Institute (GSSI), I-67100 L’Aquila, Italy}
\newcommand{\GranSasso}{INFN, Laboratori Nazionali del Gran Sasso, I-67100 Assergi, Italy}

\begin{document}

\title{Multiband observations of asymmetric binaries with LISA and LGWA: prospects for fundamental physics}

\author{Sara Gliorio\,\orcidlink{0009-0007-7207-784X}}
\email{sara.gliorio@unimib.it}
\affiliation{Dipartimento di Fisica ``G. Occhialini'', 
Universit\`a degli Studi di Milano-Bicocca, Piazza della Scienza 3, 20126 Milano, Italy}
\affiliation{\GSSI}
\affiliation{\GranSasso}

\author{Susanna Barsanti\,\orcidlink{0000-0001-7321-2512}}
\affiliation{School of Mathematics and Statistics, University College Dublin, Belfield, Dublin 4, Ireland}

\author{Andrea Maselli\,\orcidlink{0000-0001-8515-8525}}
\affiliation{\GSSI}
\affiliation{\GranSasso}

\author{Thomas P.~Sotiriou\,\orcidlink{0000-0002-9089-4866
}}
\affiliation{Nottingham Centre of Gravity \& School of Mathematical Sciences \& School of Physics and Astronomy, University of Nottingham, University Park, Nottingham, NG7 2RD, UK}

\author{Lorenzo Speri\,\orcidlink{0000-0002-5442-7267}}
\affiliation{European Space Agency (ESA), European Space Research and Technology Centre (ESTEC), Keplerlaan 1, 2201 AZ Noordwijk, the Netherlands}
\affiliation{Leiden Observatory, Leiden University, P.O. Box 9513, 2300 RA Leiden, the Netherlands}

\author{Jacopo Tissino\,\orcidlink{0000-0003-2483-6710}}
\affiliation{Theoretisch-Physikalisches Institut, Friedrich-Schiller-Universität Jena, 07743, Jena, Germany}

\begin{abstract}
We present the first multiband study of asymmetric compact 
binaries at the transition between extreme- and intermediate-mass-ratio 
inspirals, whose evolution spans the millihertz and decihertz 
gravitational-wave bands. We consider the Laser Interferometer 
Space Antenna (LISA) and the Lunar Gravitational Wave Antenna 
(LGWA) as representative detectors operating in these frequency 
bands. We investigate the potential of multiband observations 
to test General Relativity (GR) within a class of theories featuring massless
scalar fields nonminimally coupled to gravity,
in which the scalar charge of the lighter black
hole modifies the binary evolution.

We show that single-detector constraints on
deviations from GR are limited by correlations
between GR and beyond-GR parameters, which degrade the overall 
measurement precision, particularly when the final stages of the inspiral
lie outside the detector's sensitivity band.
Combining observations from LISA and LGWA significantly 
reduces these degeneracies by tracking the binary 
evolution over a broader frequency range. As a result, the joint analysis yields bounds on
the scalar charge that are up to eight times tighter
than those obtained with LISA alone.

Our results highlight the importance of detectors 
sensitive in the decihertz band as a complement to 
LISA and demonstrate the potential of multiband 
observations of intermediate-mass-ratio binaries for 
precision tests of gravity and probing additional 
fundamental fields.

\end{abstract}

\maketitle

%-----------------------------------------------------------
\section{Introduction}
\label{sec:introduction}
%-----------------------------------------------------------
Asymmetric compact binaries, in which a light
compact object inspirals around a much more
massive black hole (BH), provide a unique
laboratory for studying gravity in the strong-field
regime. Depending on their mass ratio,
these systems can be classified as
extreme-mass-ratio inspirals (EMRIs) and
intermediate-mass-ratio inspirals (IMRIs)
\cite{2017PhRvD..95j3012B,berry2019uniquepotentialextrememassratio}.
The large number of gravitational-wave (GW)
cycles accumulated during these long inspirals
allows the effects of small modifications to
the orbital dynamics to accumulate coherently
in the GW phase, making these sources
particularly promising for precision tests
of General Relativity (GR)
\cite{
1997PhRvD..56.1845R,
2007PhRvD..75d2003B,
2009PhRvD..80f4006S,
2011PhRvD..83j4027V,
2013LRR....16....7G,
2018MNRAS.478...28C,
2020PhLB..81135860P,
2020GReGr..52...81B,
Maselli:2020zgv,
2022NatAs...6..464M,
2022LRR....25....4A,
2022PhRvD.106d4029B,
2023PhRvL.131e1401B,
Speri:2024qak,
2024PhRvD.109j4079D,
2025arXiv250800516Z,
2025PhRvD.112h4075Z}.

The Laser Interferometer Space
Antenna (LISA)~\cite{colpi2024lisadefinitionstudyreport,amaroseoane2017laserinterferometerspaceantenna}
will probe different stages of the evolution
of EMRIs and IMRIs, depending on the binary
component masses. Typical EMRIs involving massive BHs can remain
in the LISA band for months to years, with the
late inspiral falling within the most sensitive
part of the detector's frequency band. Access to 
this highly relativistic regime allows LISA 
to measure the source parameters with remarkable 
precision~\cite{2017PhRvD..95j3012B,berry2019uniquepotentialextrememassratio,Speri:2026ade}.
For asymmetric binaries with less massive
primaries, however, the final stages of the
inspiral can occur at higher frequencies,
reducing the portion of the late inspiral
accessible to LISA.

To investigate the impact of these different
observational regimes, we focus on systems with
mass ratios $q=\mu/M_{\rm BH}\sim10^{-5}$--$10^{-2}$,
spanning the transition from the EMRI to the IMRI
regime. Here, $M_{\rm BH}$ and $\mu$ denote the
masses of the primary BH and secondary compact
object, respectively. We focus on primary masses in the range
$M_{\rm BH}\sim10^4$--$10^5\,M_\odot$.
For primary masses $M_{\rm BH}\sim10^5\,M_\odot$,
the GW frequency of the dominant quadrupolar
mode at the innermost stable circular orbit
(ISCO) can fall within the LISA band, although
in a region where the detector sensitivity has
already begun to degrade.
For rapidly spinning primaries with
$M_{\rm BH}\sim10^4\,M_\odot$, however,
the corresponding GW frequency can reach
values of order $1\,{\rm Hz}$, where LISA's
sensitivity is considerably reduced.
In these cases, LISA cannot fully track
the inspiral up to plunge, missing the rapid
frequency evolution that carries valuable
information about the binary parameters.
Access to this regime would require 
detectors with improved sensitivity 
at higher frequencies.

Such detectors would enable multiband GW
analyses that combine observations of the
early and late inspiral, providing complementary
information on the source properties.
Here, we consider the Lunar Gravitational Wave
Antenna (LGWA)~\cite{LGWA:2020mma,Ajith:2024mie,Tissino:2026skt},
a proposed lunar GW detector designed
to operate in the decihertz band.
At even higher frequencies, third-generation ground-based detectors such as the Einstein Telescope (ET) could probe the final stages of the inspiral for systems with less massive primary BHs.

At present, it remains uncertain whether the
operational timelines of LISA and LGWA will
allow observations of the same astrophysical
sources.\footnote{LISA
has been adopted by the European Space
Agency (ESA), with launch currently
planned for 2035, whereas LGWA remains a
proposed lunar observatory, with ongoing
development of the detector concept and the
Soundcheck pathfinder mission
~\cite{LGWA:2020mma,Ajith:2024mie}.}
The analysis presented in this paper should
therefore be regarded as a prospective assessment
of the scientific potential of joint
millihertz--decihertz observations.

In this work, we explore joint LISA--LGWA
observations as a means of testing GR within
a class of scalar-tensor theories featuring
an additional massless scalar field coupled
to gravity. The action takes the form
\begin{equation}
S\left[\mathbf{g}, \varphi, \Psi \right] =
S_0\left[\mathbf{g}, \varphi\right]
+ \alpha S_{\rm c}\left[\mathbf{g}, \varphi\right]
+ S_{\rm m}\left[\mathbf{g}, \varphi, \Psi\right]\,,
\label{action}
\end{equation}
where 
\begin{equation}
    S_0[\mathbf{g},\varphi]
    =
    \frac{1}{16\pi}
    \int d^4x\,\sqrt{-g}
    \left[
        R
        -
        \frac{1}{2}
        \nabla_\mu\varphi\,\nabla^\mu\varphi
    \right],
    \label{eq:scalar_S0}
\end{equation}
includes the Einstein--Hilbert action and the kinetic
term of the scalar field $\varphi$, with $R$ denoting
the Ricci scalar associated with the metric tensor
$\mathbf{g}$ and $g$ its determinant.
The term $S_{\rm c}$ describes nonminimal interactions
between the scalar field and gravity, with $\alpha$
collectively denoting the corresponding coupling
constants, of dimensions $[\mathrm{mass}]^n$ ($n\geq 2$).
Finally, $S_{\rm m}$ describes the matter sector, with
$\Psi$ collectively denoting the matter fields. 

The framework for describing asymmetric binaries
within the class of theories captured by the
action in Eq.~\eqref{action} was introduced in
Ref.~\cite{Maselli:2020zgv}.
It was shown that, at leading order in the mass
ratio, deviations from the Kerr geometry of
the primary BH can be neglected, while departures
from GR in the orbital dynamics are controlled
by the dimensionless scalar charge $d$ of the
secondary.
The formalism was extended to second order in
the mass ratio in Ref.~\cite{Spiers:2023cva}.
A key advantage of this framework is that the
effects of the scalar charge can be incorporated
as a modular correction to a baseline GR
waveform model.

Specifically, the scalar charge introduces
an additional radiation channel, modifying
the inspiral dynamics through scalar-wave emission.
At adiabatic order, the waveform amplitudes
at a given orbital configuration remain the
same as in GR, while the energy flux governing
the evolution of the orbital parameters receives
an additional contribution and can be written as
\begin{equation}
    \dot{E}
    =
    \dot{E}_{\rm grav}
    +
    d^2\dot{E}_{\rm scalar}\ ,
    \label{eq:total_flux}
\end{equation}
where $\dot{E}_{\rm grav}$ and $\dot{E}_{\rm scalar}$
denote the gravitational and scalar energy fluxes,
respectively, with the latter evaluated for unit
scalar charge.
Since $\dot{E}_{\rm scalar}$ is dominated by
dipolar radiation, its contribution relative to
the gravitational flux is larger at large orbital
separations (equivalently, at low frequencies),
where asymmetric binaries accumulate a large
number of GW cycles.

Within this framework, the effective scalar
charge $d$ parametrizes the leading-order effects
of the scalar sector on the inspiral dynamics
in a theory-agnostic manner.
Constraints on $d$ can, however, be translated
into bounds on the fundamental coupling constants
of a specific theory. As an example, we consider
shift-symmetric scalar Gauss--Bonnet (GB) gravity,
in which a linear coupling between the scalar
field and the GB invariant can endow BHs with
scalar hair~\cite{Sotiriou_2014,Sotiriou_2014_example}.

While adiabatic waveform models for generic orbits in these theories are approaching the level of maturity required for implementation in LISA data-analysis pipelines~\cite{Gliorio:2026yvh}, previous studies have 
investigated the ability of next-generation 
detectors to constrain scalar charges~\cite{2022NatAs...6..464M,Speri:2024qak}
and assessed potential systematic errors arising
from waveform mismodeling~\cite{Barsanti:2026ulr}.

Here, we extend these analyses to systems with
larger mass ratios, spanning the transition from
the EMRI to the IMRI regime, and investigate
their joint observation with LISA and LGWA.
We focus on circular equatorial inspirals around
rapidly spinning Kerr BHs, employing fully
relativistic waveform models at leading order
in the mass ratio.
We perform a Bayesian parameter estimation
analysis to assess the precision with which
the two detectors, individually and jointly,
can measure the binary parameters and constrain
deviations from GR associated with the scalar
charge.

We find that the two detectors provide complementary
information on the source parameters.
While LISA is more sensitive to the effects of
the scalar charge, LGWA probes the late inspiral,
providing additional information on the component
masses and primary BH spin.
Combining the two observations significantly
reduces the degeneracies between the scalar charge
and these intrinsic parameters, yielding tighter
95\% credible upper limits on the scalar charge
than those obtained with LISA alone.

The paper is organized as follows.
In Sec.~\ref{sec:SNR_study}, we investigate the
detectability of asymmetric binaries with LISA,
LGWA, and ET, identifying the region of parameter
space most relevant for multiband observations.
In Sec.~\ref{sec:source_selection}, we introduce
the binary configurations considered in the
parameter estimation analysis.
Section~\ref{sec:methods} describes the Bayesian
inference framework adopted for individual
and joint observations with LISA and LGWA.
In Sec.~\ref{sec:results}, we present the
parameter estimation results, quantify the
benefits of multiband observations, and derive
constraints on the scalar charge and the coupling
constant of scalar GB gravity.
Finally, in Sec.~\ref{sec:discussion}, we discuss
the main results, limitations, and possible
extensions of this work.

Throughout this work, we use geometrized units
with $G=c=1$ and adopt the Planck 2018 cosmological
parameters~\cite{Planck:2018vyg} to convert between
luminosity distance and redshift.
%-----------------------------------------------------------
\section{Multiband detectability of asymmetric binaries}\label{sec:SNR_study}
%-----------------------------------------------------------
We begin by identifying the region of parameter
space most relevant for a multiband analysis. To this end, we study the signal-to-noise 
ratio (SNR) in each detector as a function of the source-frame primary BH mass and redshift, while fixing the source-frame secondary mass 
and the dimensionless primary BH spin to $\mu=10\,M_\odot$ and 
$a/M_{\rm BH}=0.95$, respectively.
For this detectability study, we assume vacuum
GR and restrict the analysis to circular
equatorial inspirals.

We adopt a rapidly spinning primary as
an astrophysically plausible configuration
~\cite{Reynolds_2021}. High prograde spins are particularly favorable
for multiband observations, since the ISCO
moves to smaller radii as the spin increases,
allowing the inspiral to reach higher frequencies
before plunge.
We vary the primary mass within $3\times10^3 \leq M_{\rm BH}/M_\odot \leq 10^7$ and the redshift 
over $0.05 \leq z \leq 2$. 

The detector response generally depends on 
both the sky position of the source and 
the orientation of the binary. For this detectability study, we adopt a
simplified approach in which the SNR is
computed directly from the GW polarizations
$\tilde{h}_{+,\times}$, without explicitly
accounting for the detector response. For each configuration, the waveform is generated
using the detector-frame masses,
$M_{\rm BH}^{\rm det}=(1+z)M_{\rm BH}$ and
$\mu^{\rm det}=(1+z)\mu$.
Throughout this section, $M_{\rm BH}$ and $\mu$
denote the source-frame masses, unless otherwise
specified.

For each binary configuration, we generate ten
independent realizations of the angular parameters
$(\theta_S,\phi_S,\theta_K,\phi_K)$, assuming
isotropic distributions for the source sky position
and the primary BH spin orientation.
We compute the SNR for each realization and
average the resulting values.
This procedure accounts for the orientation of
the binary relative to the observer, but does not
include the detector antenna pattern functions.

The frequency-domain GW polarizations are generated
with the \texttt{FastEMRIWaveforms} (FEW) framework,
which describes the inspiral waveform as a sum
over the relevant harmonic modes
~\cite{Chapman-Bird:2025xtd,FastEMRIWaveforms_v2,
Katz_2021,Chua_2021,Speri_2024,Mathews:2025txc,
burke_2026_21392502}.
For each detector, the SNR is computed using the
standard noise-weighted inner product of the
signal with itself in the frequency domain,
\begin{equation}
    \mathrm{SNR}^2 =
    4\int_{f_{\rm min}}^{f_{\rm max}}
    \frac{|\tilde{h}_+(f)|^2+
          |\tilde{h}_\times(f)|^2}
         {S_n(f)}\,df\,,
\end{equation}
where $S_n(f)$ is the one-sided strain-equivalent
noise power spectral density (PSD).
The integration limits, $f_{\rm min}$ and
$f_{\rm max}$, depend on the detector, the
adopted observation time, and the harmonic
content retained in the waveform.
The procedure used to select the relevant
harmonics and determine the corresponding
frequency interval is described in
App.~\ref{app:SNR}.

For LISA, we adopt a noise model that includes
the instrumental noise described in
Ref.~\cite{babak2026lisasensitivitysnrcalculations}
and the Galactic confusion foreground from white
dwarf binaries described in
Ref.~\cite{Mangiagli_2020}, evaluated assuming
a four-year observation.
For LGWA, we adopt the fiducial lunar noise model of
Ref.~\cite{Tissino:2026skt}, considering an array
of four stations with identical sensitivities and
uncorrelated noise.
The single-station PSD is therefore divided by
a factor of four to account for the sensitivity
of the full array.
For ET, we adopt the sensitivity curve for the
$10\,{\rm km}$ baseline configuration presented in
Ref.~\cite{dupletsa2026assessingimpactinstrumentalrequirements}.

\begin{figure}
\centering
\includegraphics[width=0.9\linewidth]{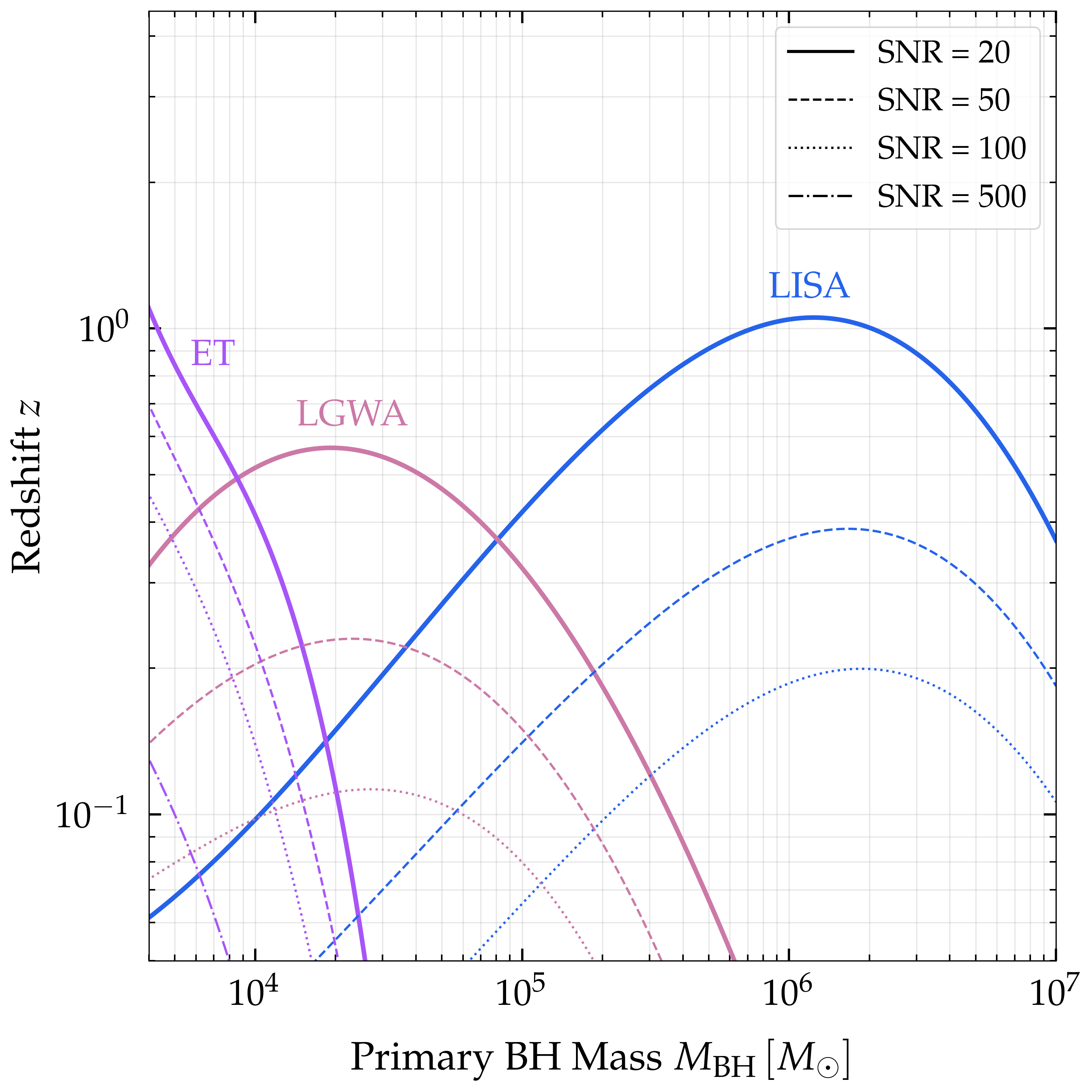}
\caption{
Detection horizons in the source-frame primary BH
mass--redshift plane for LISA (blue), LGWA (pink),
and ET (purple), assuming circular equatorial
inspirals with source-frame secondary mass
$\mu=10\,M_\odot$ and primary BH spin
$a/M_{\rm BH}=0.95$.
The solid, dashed, dotted, and dash-dotted curves
correspond to SNR thresholds of 20, 50, 100,
and 500, respectively.
For LISA and LGWA, we consider a one-year
observation ending at the ISCO or at an earlier
frequency cutoff if the final stages of the
inspiral extend beyond the adopted detector
bandwidth.
For ET, the observation extends from the entry
of the $(\ell,m)=(10,10)$ harmonic into the
detector band until the ISCO.
}
\label{fig:figure_1}
\end{figure}

Figure~\ref{fig:figure_1} shows the resulting
detection horizons in the plane spanned by the
source-frame primary BH mass and redshift,
for four reference SNR thresholds,
$\mathrm{SNR}_{\rm thr}=20$, $50$, $100$,
and $500$. 
Here, the detection horizons are defined by
the redshifts at which the SNR averaged over
the angular realizations equals the adopted
threshold. The corresponding curves are distinguished by different line styles, as indicated in the figure. For visualization purposes, the horizon curves
have been mildly smoothed to suppress small
numerical fluctuations without altering their
overall dependence on the primary BH mass.

For the detectability study shown in
Fig.~\ref{fig:figure_1}, we consider a one-year
observation for both LISA and LGWA, allowing
their detection horizons to be compared for
the same observation duration.
The observation ends at the ISCO whenever
the inspiral remains within the adopted
detector frequency range, or at an earlier
frequency cutoff otherwise.
The harmonic content is restricted accordingly,
as detailed in App.~\ref{app:SNR}.
In practice, most of the SNR in LGWA is
accumulated during the final stages of the
inspiral, whereas LISA is sensitive to a
longer portion of the orbital evolution.

For ET, the observation window is determined
by the detector's lower frequency cutoff.
The observation begins when the highest-frequency
harmonic considered, $(\ell,m)=(10,10)$, enters
the detector band and continues until the ISCO.
Depending on the primary mass and redshift,
the resulting in-band duration can extend to
several hours.
However, most of the SNR is not necessarily
accumulated over this entire interval.
Higher harmonics are generally subdominant,
while the dominant $(2,2)$ mode enters the ET
band much closer to the ISCO.
For sufficiently massive systems, the dominant
mode remains below the ET lower frequency cutoff
throughout the inspiral.
Further details are provided in App.~\ref{app:SNR}.

The three detectors probe different regions of
the GW frequency spectrum, with LISA primarily
sensitive to millihertz frequencies, LGWA
covering the intermediate range from millihertz
to hertz, and ET extending to frequencies above
approximately $1\,{\rm Hz}$.
Their complementary frequency coverage allows
them to probe binaries across different ranges
of primary BH masses.

LGWA reaches its largest detection horizon,
$z\simeq0.5$, for primary masses of a few
$10^4\,M_\odot$.
At larger masses, the horizon rapidly decreases
because the late inspiral shifts toward
frequencies below the most sensitive part of
the LGWA band.
LISA shows the opposite trend over the low-mass
portion of the parameter space: its horizon
initially increases with $M_{\rm BH}$, reaching
a maximum redshift of $z\simeq1$ for primary
masses of order $10^6\,M_\odot$, before decreasing
again at larger masses.
In contrast, ET is most sensitive to the lowest
primary masses considered,
$M_{\rm BH}\sim\text{few}\times10^3\,M_\odot$,
reaching redshifts of $z\simeq1$ for the lowest
SNR threshold.
Its detection horizon decreases steeply with
increasing primary mass as the late inspiral
shifts toward lower frequencies, becoming
restricted to low redshifts for
$M_{\rm BH}\gtrsim10^4\,M_\odot$.

The overlap between the LISA and LGWA detection
horizons identifies the region of parameter space
most relevant for our multiband analysis.
For primary masses in the range
$M_{\rm BH}/M_\odot\sim10^4$--$10^5$,
the same binary could be observed during its
earlier inspiral with LISA and during its later
evolution, closer to plunge, with LGWA.
Increasing the SNR threshold from 20 to 50 or
100 reduces the accessible redshift range but
does not substantially change the primary mass
range over which the two detectors have
complementary sensitivities.
We therefore restrict the subsequent multiband
parameter estimation analysis to binaries in
this mass range.

\begin{figure}
   \centering
   \includegraphics[width=\linewidth]{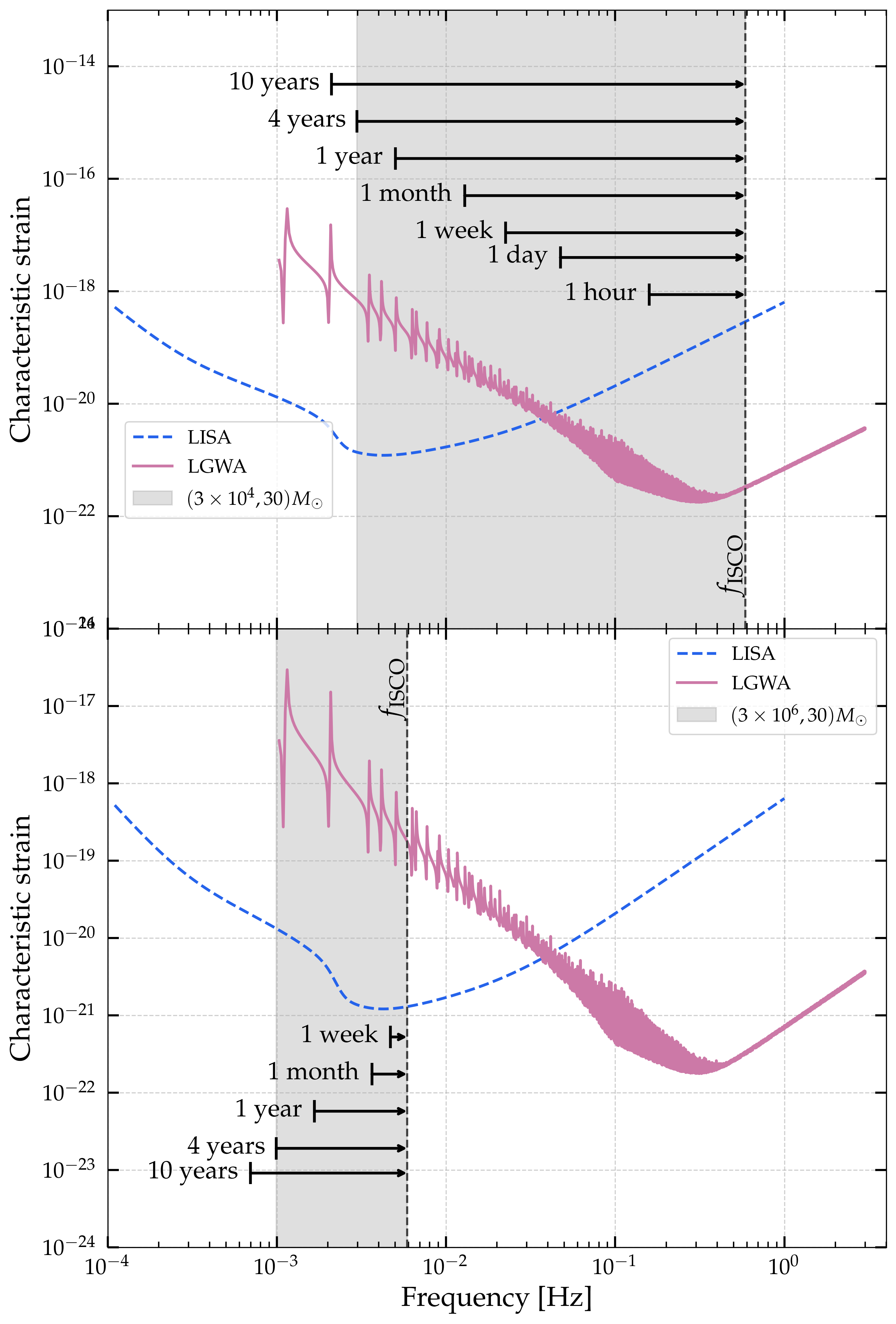}
   \caption{
Characteristic noise strains,
$h_n(f)=\sqrt{fS_n(f)}$, where $S_n(f)$ is the
strain-equivalent noise PSD, for LISA (blue
dashed curve) and LGWA (pink solid curve),
together with the frequency evolution of the
dominant $(\ell,m)=(2,2)$ GW mode for two
representative asymmetric binaries.
The upper panel shows an IMRI with
$(M_{\rm BH},\mu)=(3\times10^4,30)\,M_\odot$,
while the lower panel shows an EMRI with
$(M_{\rm BH},\mu)=(3\times10^6,30)\,M_\odot$.
Both systems have primary BH spin
$a/M_{\rm BH}=0.95$, and the component masses
are expressed in the detector frame.
The shaded regions indicate the frequency
intervals swept by the $(2,2)$ mode during
the final four years of inspiral before plunge,
while the horizontal arrows indicate the
frequency intervals swept during different
periods preceding plunge.
All intervals terminate at the quadrupolar
GW frequency at the ISCO,
$f_{\rm ISCO}=2f_\phi^{\rm ISCO}$, marked by
the vertical dashed line, where
$f_\phi^{\rm ISCO}$ is the azimuthal orbital
frequency at the ISCO.
}
\label{fig:figure_2}
\end{figure} 

To further illustrate the complementarity of LISA
and LGWA, we examine how the GW frequency evolves
across their sensitivity bands.
Figure~\ref{fig:figure_2} compares the
characteristic noise strains of the two detectors
with the frequency evolution of two representative
binaries: an IMRI with
$(M_{\rm BH},\mu)=(3\times10^4,30)\,M_\odot$
and an EMRI with
$(M_{\rm BH},\mu)=(3\times10^6,30)\,M_\odot$.
For both configurations, the component masses
are expressed in the detector frame.
The shaded regions mark the frequency intervals
swept by the dominant $(\ell,m)=(2,2)$ mode
during the final four years of inspiral before
plunge, while the horizontal arrows indicate
the frequency intervals swept during shorter
periods preceding plunge.\footnote{
For clarity, Figure~\ref{fig:figure_2} shows only
the dominant quadrupolar mode.
The waveform generation and SNR calculations
can include harmonics up to $\ell=10$, subject
to the detector bandwidth and the harmonic
selection procedure described in
App.~\ref{app:SNR}.}

The upper panel of Fig.~\ref{fig:figure_2}
shows that the lighter system evolves from
millihertz frequencies, where LISA is most
sensitive, toward higher frequencies accessible
to LGWA, which probes the final stages of
the inspiral.
The horizontal arrows illustrate how the IMRI
sweeps through the frequency range where LGWA
is most sensitive in less than a week.
Most of the LGWA SNR is therefore accumulated
during the final stages of the inspiral.

For the system with the more massive primary,
shown in the lower panel, the GW frequency
at the ISCO lies in the millihertz band.
The inspiral thus remains predominantly within
the LISA sensitivity band, reaching frequencies
at which LGWA is less sensitive.

%-----------------------------------------------------------
\section{Binary configurations and observation windows}
\label{sec:source_selection}
%-----------------------------------------------------------
Based on the overlap between the LISA and LGWA
detection horizons and assuming that both
detectors are operational during the relevant
stages of the inspiral, we select detector-frame
primary BH masses in the range
$10^4\leq M_{\rm BH}/M_\odot\leq10^5$.
These configurations are representative of
binaries consisting of a stellar-mass compact
object orbiting an intermediate-mass BH
~\cite{Greene_2020}.
We consider two secondary masses,
$\mu=5\,M_\odot$ and $50\,M_\odot$, chosen to
span a range of stellar-mass compact objects
relevant to ground-based GW observations~\cite{theligoscientificcollaboration2026gwtc50introductionversion50}. 
Throughout the remainder of the analysis,
$M_{\rm BH}$ and $\mu$ denote detector-frame
masses, unless otherwise specified.

We fix the dimensionless primary BH spin to
$a/M_{\rm BH}=0.95$.
For all configurations, we adopt the same
reference values for the sky position of the
source, $(\theta_S,\phi_S)=(0.8,2.2)$,
the orientation of the primary BH spin,
$(\theta_K,\phi_K)=(1.6,1.2)$, and the initial
azimuthal orbital phase, $\Phi_{\phi0}=2.5$.
All angles are expressed in radians.

For each binary configuration, we choose the
luminosity distance $D_L$ such that the SNR
accumulated over one year of LISA observation
is $\mathrm{SNR}_{\rm LISA}=50$.\footnote{Previous studies have shown that
realistic searches can detect EMRI signals
at SNRs as low as 30~\cite{2004CQGra..21S1595G,2026PhRvD.113b4061S}.} The resulting luminosity distances correspond
to redshifts in the range $0.026\lesssim z\lesssim0.43$, consistent with those of observed intermediate-mass BH candidates~\cite{Greene_2020}. Unlike in the simplified SNR calculation
of Sec.~\ref{sec:SNR_study}, here we account
for the full LISA detector response using
the $A$ and $E$ channels of second-generation
time-delay interferometry (TDI).

For computational efficiency, we terminate the
LISA waveform when the frequency of the highest
available harmonic, $(\ell,m)=(10,10)$, reaches
the Nyquist frequency associated with the
adopted sampling interval. This condition determines the dimensionless
orbital separation
$p_{\rm final}^{\rm LISA}/M_{\rm BH}$
at the end of the LISA observation. For LGWA, we consider the final day of inspiral,
ending at the separatrix $p_{\rm sep}/M_{\rm BH}$,
which coincides with the ISCO for the circular
equatorial orbits considered here. Details of the waveform generation and the
determination of the initial and final orbital
configurations are provided in
App.~\ref{app:waveform_generation}, where we
also quantify the impact of the adopted
observation windows on the accumulated SNR.

To characterize the relative timing of the
two observations, we compute the time interval
$\Delta T(p_{\rm final}^{\rm LISA},p_{\rm sep})$
between the end of the LISA observation and
plunge for each injected configuration. Table~\ref{tab:configurations} summarizes the
selected binary configurations and the portions
of the inspiral probed by each detector.
The latter are specified in terms of the
dimensionless semilatus rectum $p/M_{\rm BH}$,
which coincides with the dimensionless
Boyer--Lindquist radius for circular orbits,
and the azimuthal orbital frequency $f_\phi$.

For most configurations, the LISA observation
ends before the beginning of the LGWA observation,
so that the two detectors probe temporally
separated portions of the same inspiral. The observation windows partially overlap for
$(M_{\rm BH},\mu)=(10^5,50)\,M_\odot$, while
the two observations are nearly contiguous for
$(M_{\rm BH},\mu)=(5\times10^4,50)\,M_\odot$. The multiband analysis does not require
temporally overlapping observations, provided
that their relative timing is consistently
accounted for in the waveform model.

\begin{table*}
\centering
\setlength{\tabcolsep}{4pt}
\begin{tabular}{cccccc|cc|cc}
\hline\hline
$M_{\rm BH}$ & $\mu$ & $z$ & $D_L$ &
$\Delta T$ & $\mathrm{SNR}_{\rm LGWA}$ &
\multicolumn{2}{c|}{LISA} &
\multicolumn{2}{c}{LGWA} \\
\cline{7-10}
$[M_\odot]$ & $[M_\odot]$ & &
[Gpc] & [days] & &
$p/M_{\rm BH}$ & $f_\phi$ [Hz] &
$p/M_{\rm BH}$ & $f_\phi$ [Hz] \\
\hline\hline
$10^4$ & $5$ & 0.026 & 0.12 & 30 & 181 &
64.3--33.6 & 0.0063--0.017 &
14.0--$p_{\rm sep}/M_{\rm BH}$ & 0.061--0.88 \\

$10^4$ & $50$ & 0.16 & 0.80 & 3 & 85 &
112.3--33.6 & 0.0027--0.017 &
25.2--$p_{\rm sep}/M_{\rm BH}$ & 0.025--0.88 \\

$5\times10^4$ & $5$ & 0.06 & 0.28 & 12 & 102 &
28.1--11.5 & 0.0043--0.017 &
6.0--$p_{\rm sep}/M_{\rm BH}$ & 0.041--0.18 \\

$5\times10^4$ & $50$ & 0.33 & 1.77 & 1 & 53 &
50.0--11.5 & 0.0018--0.017 &
11.0--$p_{\rm sep}/M_{\rm BH}$ & 0.017--0.18 \\

$10^5$ & $5$ & 0.09 & 0.41 & 7 & 56 &
19.6--7.0 & 0.0037--0.017 &
4.2--$p_{\rm sep}/M_{\rm BH}$ & 0.034--0.088 \\

$10^5$ & $50$ & 0.43 & 2.41 & 0.7 & 31 &
35.2--7.0 & 0.0015--0.017 &
7.6--$p_{\rm sep}/M_{\rm BH}$ & 0.015--0.088 \\
\hline\hline
\end{tabular}
\caption{
Binary configurations used in the multiband analysis
with LISA and LGWA.
The component masses $M_{\rm BH}$ and $\mu$,
as well as the azimuthal orbital frequencies
$f_\phi$, are expressed in the detector frame.
All systems have dimensionless primary BH spin
$a/M_{\rm BH}=0.95$.
For each configuration, the luminosity distance
$D_L$ is chosen such that the SNR accumulated over
one year of LISA observation is
$\mathrm{SNR}_{\rm LISA}=50$.
The table reports the source redshift $z$,
the luminosity distance $D_L$, the time interval
$\Delta T$ between the end of the LISA observation
and plunge for the injected configuration, and
the LGWA SNR accumulated during the final day
before plunge.
For each detector, we also report the ranges
of dimensionless orbital separation $p/M_{\rm BH}$
and azimuthal orbital frequency $f_\phi$ covered
by the observation.
The LGWA observation extends down to the
separatrix $p_{\rm sep}/M_{\rm BH}$.
}
\label{tab:configurations}
\end{table*}

%-----------------------------------------------------------
\section{Bayesian inference}\label{sec:methods}
%-----------------------------------------------------------
We perform a Bayesian parameter estimation analysis
to assess the ability of LISA and LGWA to measure
the parameters of asymmetric binaries and constrain
departures from GR, considering both individual
and joint multiband observations.

%-----------------------------------------------------------
\subsection{Signal model and parameters}
%-----------------------------------------------------------

For each binary configuration listed in
Tab.~\ref{tab:configurations}, we generate
a GW signal assuming GR, by setting the scalar
charge to zero ($d=0$).
We then recover the injected signal using either
GR or beyond-GR waveform templates, with the
latter including $\Lambda=d^2$ as an additional
parameter. The GR analysis also provides a reference
for assessing the impact of the scalar charge
on parameter estimation and, more generally,
for investigating the largely unexplored
potential of multiband IMRI observations
with relativistic waveform models.

Both the injected and recovery waveforms are
generated with \texttt{ModifiedEMRIWaveforms} (MEW)
~\cite{MEW_zenodo}, a framework built on FEW
that produces waveforms in GR and in scalar-tensor
theories featuring a massless scalar field.
The construction and interpolation of the scalar
flux grid implemented in MEW are described in
App.~\ref{app:scalar_flux_grid}, while further
details of the waveform generation are provided
in App.~\ref{app:waveform_generation}.

For the GR recovery, we sample the ten parameters
\begin{equation}
\begin{aligned}
\boldsymbol{\theta}_{\rm GR}=\bigg(
&\ln\left(\frac{M_{\rm BH}}{M_\odot}\right),
\ln\left(\frac{\mu}{M_\odot}\right),
\frac{a}{M_{\rm BH}},
T_{\rm evol},D_L,\\
&\cos\theta_S,\phi_S,\cos\theta_K,\phi_K,
\Phi_{\phi0}
\bigg)\,,
\end{aligned}
\end{equation}
while the beyond-GR analysis includes an
additional parameter,
\begin{equation}
\boldsymbol{\theta}_{\rm beyond\,GR}
=
\left(\boldsymbol{\theta}_{\rm GR},\Lambda\right)\,,
\label{sampledparams}
\end{equation}
where $\Lambda=d^2$.
We adopt $\Lambda$, rather than $d$, as a sampling
parameter, since the scalar contribution to 
the energy flux depends quadratically on the 
scalar charge, as shown in Eq.~\eqref{eq:total_flux}.
Following Ref.~\cite{Speri:2024qak}, we extend the sampling domain to negative values of $\Lambda$, even though the physical scalar charge requires $\Lambda\geq0$. This choice improves the efficiency of Markov
chain Monte Carlo (MCMC) sampling by allowing
the chains to explore the posterior across
the GR limit, $\Lambda=0$, rather than placing
this limit at the boundary of the sampling domain. 

To derive physical constraints, we retain only
posterior samples with $\Lambda>0$ and apply
importance reweighting using the Jacobian of
the corresponding parameter transformation.
Specifically, we adopt a uniform prior on the
scalar charge $d$ when deriving its credible
upper limits, while a separate reweighting
is used to obtain constraints under a uniform
prior on the GB coupling length scale
$\sqrt{\alpha}$.
Further details are provided in
App.~\ref{app:MCMC_setting}.

In EMRI parameter estimation, the initial orbital
configuration is typically parametrized by the
dimensionless semilatus rectum $p_0/M_{\rm BH}$.
Here, we instead sample the evolution time
$T_{\rm evol}$, which we find improves the
convergence of the MCMC sampling.
We define $T_{\rm evol}$ as the time required
for the binary to evolve from the initial
to the final orbital separation of the LISA
observation.

We condition the analysis on the GW frequency
of the dominant quadrupolar mode at the end
of the LISA observation and assume that the
relative timing of the LISA and LGWA observations
is known.
These assumptions allow us to determine the
initial orbital configurations for both detectors
from the sampled intrinsic parameters.
The numerical procedure used to construct the
corresponding waveforms is described in
App.~\ref{app:waveform_generation}.
%-----------------------------------------------------------
\subsection{Likelihood and multiband combination}
%-----------------------------------------------------------

For each detector, assuming stationary Gaussian
noise, we evaluate the log-likelihood in the
frequency domain, up to an additive constant,
as
\begin{equation}
\ln \mathcal{L}
=
-\frac12
\left\langle
s-h(\boldsymbol{\theta})
\middle|
s-h(\boldsymbol{\theta})
\right\rangle\ ,
\end{equation}
where $s$ denotes the simulated data,
$h(\boldsymbol{\theta})$ is the recovery waveform,
and $\langle\cdot|\cdot\rangle$ denotes the
standard noise-weighted inner product, evaluated
using the corresponding noise PSD.
For each detector, the total log-likelihood is
obtained by summing the contributions from the
individual measurement channels, assuming
uncorrelated noise between them.

We adopt the zero-noise approximation, setting
the simulated data equal to the injected GR
waveform, $s=h_{\rm GR}$, while accounting for
the detector noise through the corresponding PSD.
This removes fluctuations associated with
individual noise realizations and allows us
to assess the statistical constraining power
of the detectors within the adopted waveform
model.

We consider three observational scenarios:
LISA alone, LGWA alone, and a joint multiband
analysis combining the two datasets.
Assuming statistically independent noise in
the two detectors, the multiband likelihood
factorizes into the product of the individual
likelihoods, or equivalently,
\begin{equation}
\ln \mathcal{L}_{\rm MB}(\boldsymbol{\theta})
=
\ln \mathcal{L}_{\rm LISA}(\boldsymbol{\theta})
+
\ln \mathcal{L}_{\rm LGWA}(\boldsymbol{\theta})\,.
\end{equation}
This construction assumes that the signals
observed by the two detectors have been correctly
associated with the same astrophysical source.
For the systems considered here, the relatively
high SNRs and the resulting measurement precision
on the intrinsic parameters are expected to
facilitate such an association.

%-----------------------------------------------------------
\subsection{Detector response and noise}
%-----------------------------------------------------------

In the Bayesian analysis, we account for the
detector responses by projecting the GW waveforms
onto the corresponding detector observables
before evaluating the likelihood.
For LISA, we use the
t\texttt{fastlisaresponse} package~\cite{Katz_2022}
to compute the second-generation TDI observables
in the $A$ and $E$ channels.
For LGWA, we project the waveform onto the
detector tensors associated with the two
orthogonal horizontal measurement directions.
This projection accounts for the time-dependent
orientation of the detector and the motion
of the Moon.
The frequency-dependent lunar response is
incorporated through the strain-equivalent
noise PSD.
Further details of the LGWA response
implementation are provided in
App.~\ref{app:detector_response}.

For LISA, we adopt the PSDs of the $A$ and $E$
channels of second-generation TDI, including
both instrumental noise
~\cite{babak2026lisasensitivitysnrcalculations}
and the Galactic confusion foreground from
white dwarf binaries~\cite{Mangiagli_2020}, evaluated assuming a four-year observation.
For LGWA, we adopt the same strain-equivalent
noise PSD as in Sec.~\ref{sec:SNR_study},
accounting for the combined sensitivity of
four stations.

%-----------------------------------------------------------
\subsection{Sampling}
%-----------------------------------------------------------

We sample the posterior distributions using
the \texttt{Eryn} MCMC framework
~\cite{Karnesis:2023ras}.
The same inference pipeline is adopted throughout
the analysis, with the sampling strategy adapted
to the observational scenario and recovery model.
Details of the adopted priors, proposal
distributions, walker initialization, and
convergence criteria are provided in
App.~\ref{app:MCMC_setting}.

%-----------------------------------------------------------
\section{Parameter estimation results}\label{sec:results}
%-----------------------------------------------------------

%-----------------------------------------------------------
\subsection{Impact of the scalar charge on parameter estimation with LISA}
\label{subsec:lisa_parameter_estimation}
%-----------------------------------------------------------

\begin{figure}
\centering
\includegraphics[width=0.9\linewidth]{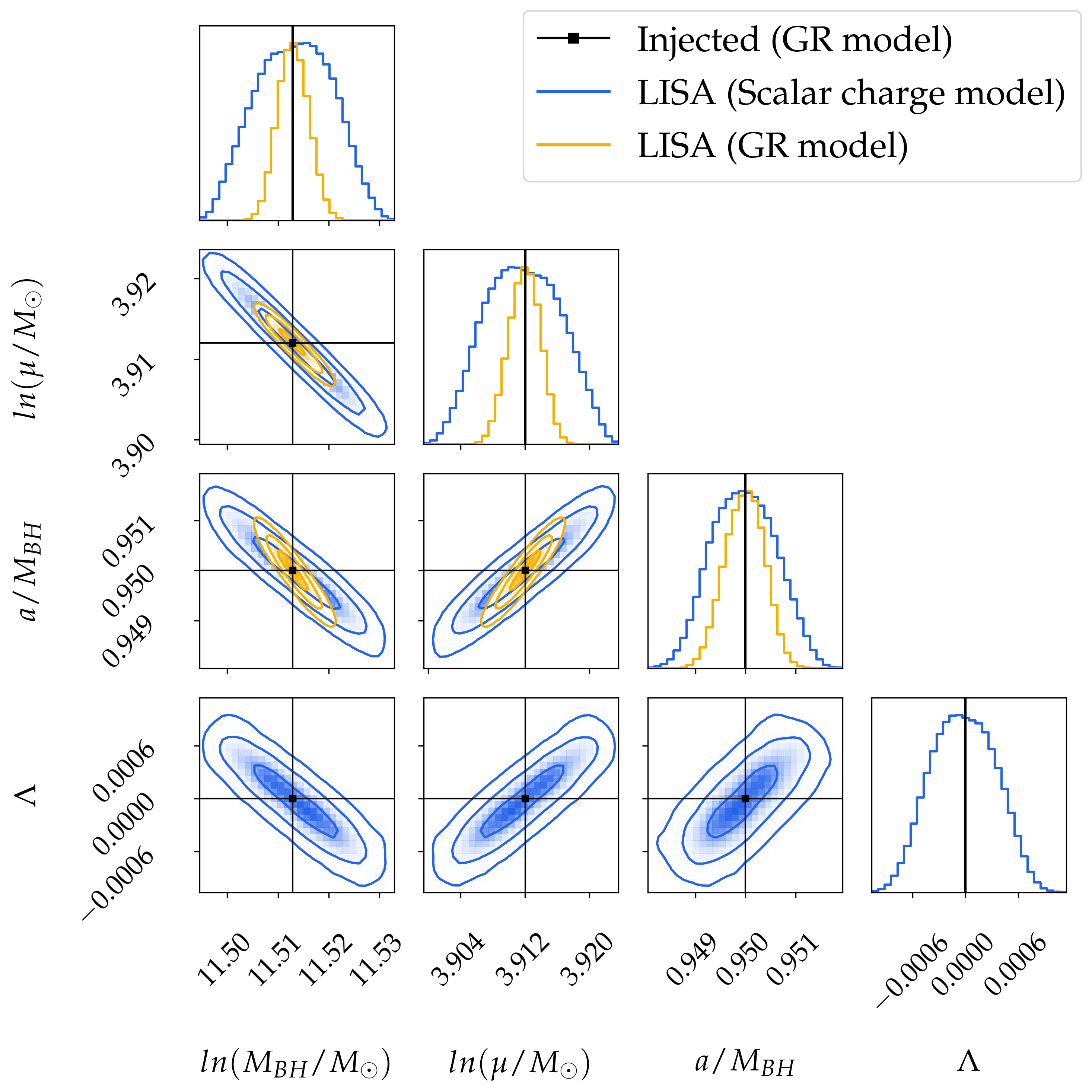}
\caption{
Comparison of the posterior distributions obtained
with the GR and scalar-charge recovery models for
the $(M_{\rm BH},\mu)=(10^5,50)\,M_\odot$
binary listed in Tab.~\ref{tab:configurations},
with dimensionless primary BH spin
$a/M_{\rm BH}=0.95$.
The component masses are expressed in the
detector frame.
The LISA observation covers one year of the
earlier inspiral.
The injected signal is generated assuming GR,
with $d=0$, and recovered using either a GR
template (yellow) or a scalar-charge template
(blue), which includes the additional sampling
parameter $\Lambda$.
We show the posterior distributions of
$\ln(M_{\rm BH}/M_\odot)$, $\ln(\mu/M_\odot)$,
and $a/M_{\rm BH}$, together with $\Lambda$,
whose sampling domain is extended to negative
values as described in Sec.~\ref{sec:methods}.
Since $\Lambda$ is not sampled in the GR recovery,
its posterior distribution and correlations with
the remaining parameters are shown only for the
scalar-charge model.
The black lines and squares indicate the injected
parameter values.
The contours correspond to the $1\sigma$-, $2\sigma$-,
and $3\sigma$-equivalent credible regions.
}
\label{fig:figure_3}
\end{figure}

Allowing the scalar charge to vary 
introduces degeneracies with the intrinsic
binary parameters, leading to broader 
posterior distributions compared to the GR 
recovery.
This effect is illustrated in
Fig.~\ref{fig:figure_3} for the $(M_{\rm BH},\mu)=(10^5,50)\,M_\odot$ binary.
For this configuration, the measurement 
uncertainties on the primary and secondary 
masses increase by factors of approximately 
$2.6$ and $2.5$, respectively, while the 
uncertainty on the primary BH spin increases
by a factor of about $1.7$.

The posterior distributions exhibit strong
correlations between $\Lambda$ and the component
masses and primary BH spin.
For this configuration, the corresponding
correlation coefficients are
$\rho_{\Lambda,\ln M_{\rm BH}}=-0.912$,
$\rho_{\Lambda,\ln\mu}=0.907$, and
$\rho_{\Lambda,a/M_{\rm BH}}=0.768$.
These correlations arise because the additional
scalar contribution to the energy flux in
Eq.~\eqref{eq:total_flux} modifies the orbital
evolution and, consequently, the accumulated
GW phase.
The resulting phase modifications can be
partially compensated by variations in the
component masses and primary BH spin.
Similar trends are found for the remaining
binary configurations, whose measurement
uncertainties are reported in
Tab.~\ref{tab:intrinsic_precision}
of App.~\ref{app:full_posterior_distributions}.

%-----------------------------------------------------------
\subsection{Benefits of multiband observations with LISA and LGWA}
\label{subsec:multiband_parameter_estimation}
%-----------------------------------------------------------

\begin{figure}
    \centering
    \begin{minipage}{0.85\linewidth}
        \centering
        \includegraphics[width=\linewidth]{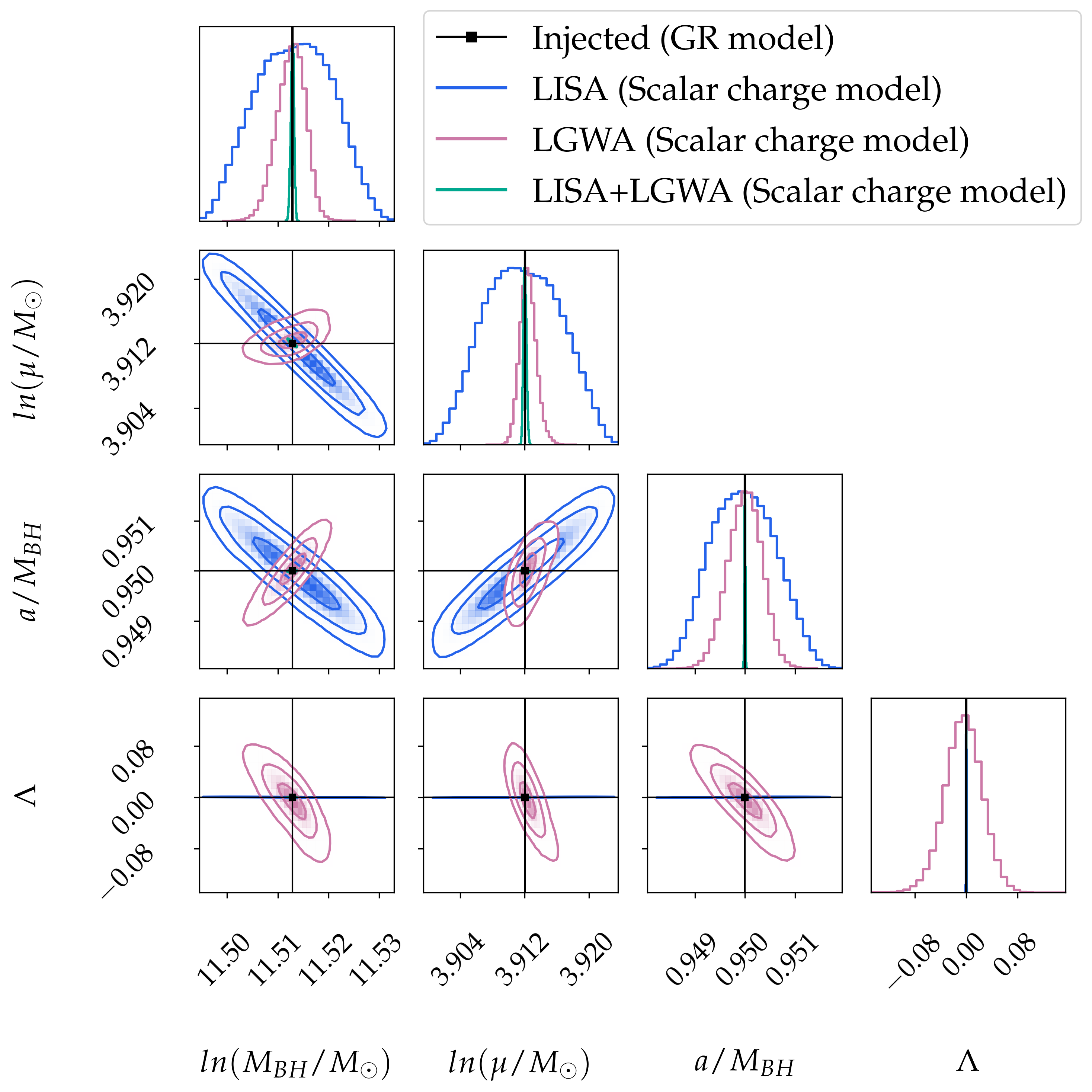}
    \end{minipage}
    \par\medskip
    \begin{minipage}{0.85\linewidth}
        \centering
        \includegraphics[width=\linewidth]{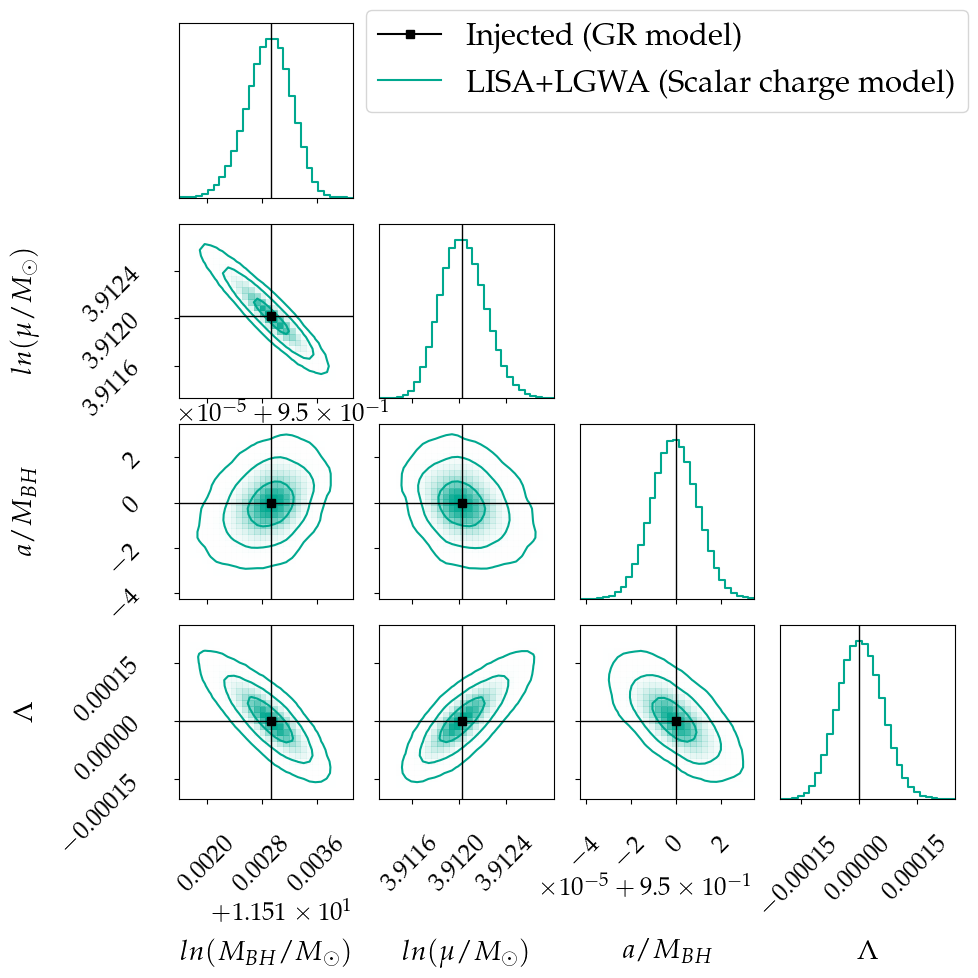}
    \end{minipage}
    \caption{
Posterior distributions of the intrinsic parameters
for the $(M_{\rm BH},\mu)=(10^5,50)\,M_\odot$
binary listed in Tab.~\ref{tab:configurations},
with dimensionless primary BH spin
$a/M_{\rm BH}=0.95$.
The component masses are expressed in the
detector frame.
The LISA observation covers one year of the
earlier inspiral, while the LGWA observation
covers the final day before plunge.
The injected signal is generated assuming GR,
with $d=0$, and recovered using the scalar-charge
model, which includes the additional sampling
parameter $\Lambda$.
The upper panel compares the posterior distributions
obtained with LISA alone (blue), LGWA alone (pink),
and their joint analysis (green).
The lower panel shows the joint posterior
distributions over a narrower parameter range.
The black lines indicate the injected parameter
values.
The contours correspond to the $1\sigma$-, $2\sigma$-,
and $3\sigma$-equivalent credible regions.
}
\label{fig:figure_4}
\end{figure}

Combining LISA and LGWA observations substantially
improves the measurement precision of the intrinsic
binary parameters by reducing their degeneracies
with the scalar charge.
Figure~\ref{fig:figure_4} illustrates this improvement
for the representative binary with
$(M_{\rm BH},\mu)=(10^5,50)\,M_\odot$,
using the scalar-charge recovery model.
The upper panel compares the posterior distributions
obtained with LISA and LGWA individually and
with their combination, while the lower panel
shows the joint posterior distributions over
a narrower parameter range.

For this configuration, the uncertainties on
the primary and secondary masses decrease by
factors of approximately $23$ and $25$, respectively,
compared to LISA alone.
The improvement is even larger for the primary
BH spin, whose uncertainty decreases by a factor
of about $65$.

Despite probing only the final stages of the inspiral,
LGWA yields tighter constraints on the component
masses and primary BH spin than LISA alone for
this configuration.
For example, the fractional uncertainty on the
secondary mass decreases from approximately
$0.45\%$ with LISA to $0.095\%$ with LGWA.
This result highlights the potential of observations
of the late inspiral to constrain the intrinsic
binary parameters, even over considerably shorter
observation times.

We also observe a change in the sign of the
correlation between the primary and secondary
masses, consistent with the frequency dependence
of mass correlations reported in
Ref.~\cite{Katz_2021}.
In our analysis, this correlation is negative
in the LISA posterior and positive in the
LGWA posterior.
This difference highlights the dependence of
parameter correlations on the portion of the
inspiral observed and the frequency-dependent
sensitivity of each detector.

The measurement of the beyond-GR parameter
$\Lambda$, however, follows a different trend.
LGWA alone yields a marginalized posterior
standard deviation of
$\sigma_\Lambda\simeq2.68\times10^{-2}$,
nearly two orders of magnitude larger than
the LISA-only uncertainty of
$\sigma_\Lambda\simeq3.51\times10^{-4}$.
This difference can be understood in terms of
the dipolar nature of scalar radiation.
The scalar contribution to the total energy flux
is relatively larger at low orbital frequencies
and decreases relative to the gravitational
contribution as the binary approaches plunge.
Thus, while the late inspiral carries valuable
information on the component masses and primary
BH spin, observations of the earlier inspiral
are more informative about the scalar charge
for this configuration.

A key benefit of the multiband analysis arises
from the different correlation structures of
the LISA and LGWA posterior distributions,
as illustrated in the upper panel of
Fig.~\ref{fig:figure_4}.
The degeneracy directions of the two individual
posteriors are not aligned, allowing the joint
analysis to constrain the binary parameters
to a substantially smaller region of parameter
space.
The joint analysis also substantially improves
the measurement precision of $\Lambda$, yielding
$\sigma_\Lambda\simeq5.35\times10^{-5}$.
This represents a reduction in the measurement
uncertainty by factors of approximately $7$
and $500$ relative to LISA and LGWA alone,
respectively.
The resulting joint posterior distributions,
shown in the lower panel of
Fig.~\ref{fig:figure_4},
are tightly localized around the injected
parameter values.

The measurement uncertainties for all six binary
configurations and observational scenarios are
summarized in Tab.~\ref{tab:intrinsic_precision},
while the full posterior distributions for the
representative configuration considered here
are shown in
App.~\ref{app:full_posterior_distributions}.

%-----------------------------------------------------------
\subsection{Multiband constraints on the scalar charge}
\label{subsec:scalar_charge_constraints}
%-----------------------------------------------------------

\begin{figure}
    \centering
    \includegraphics[width=\linewidth]{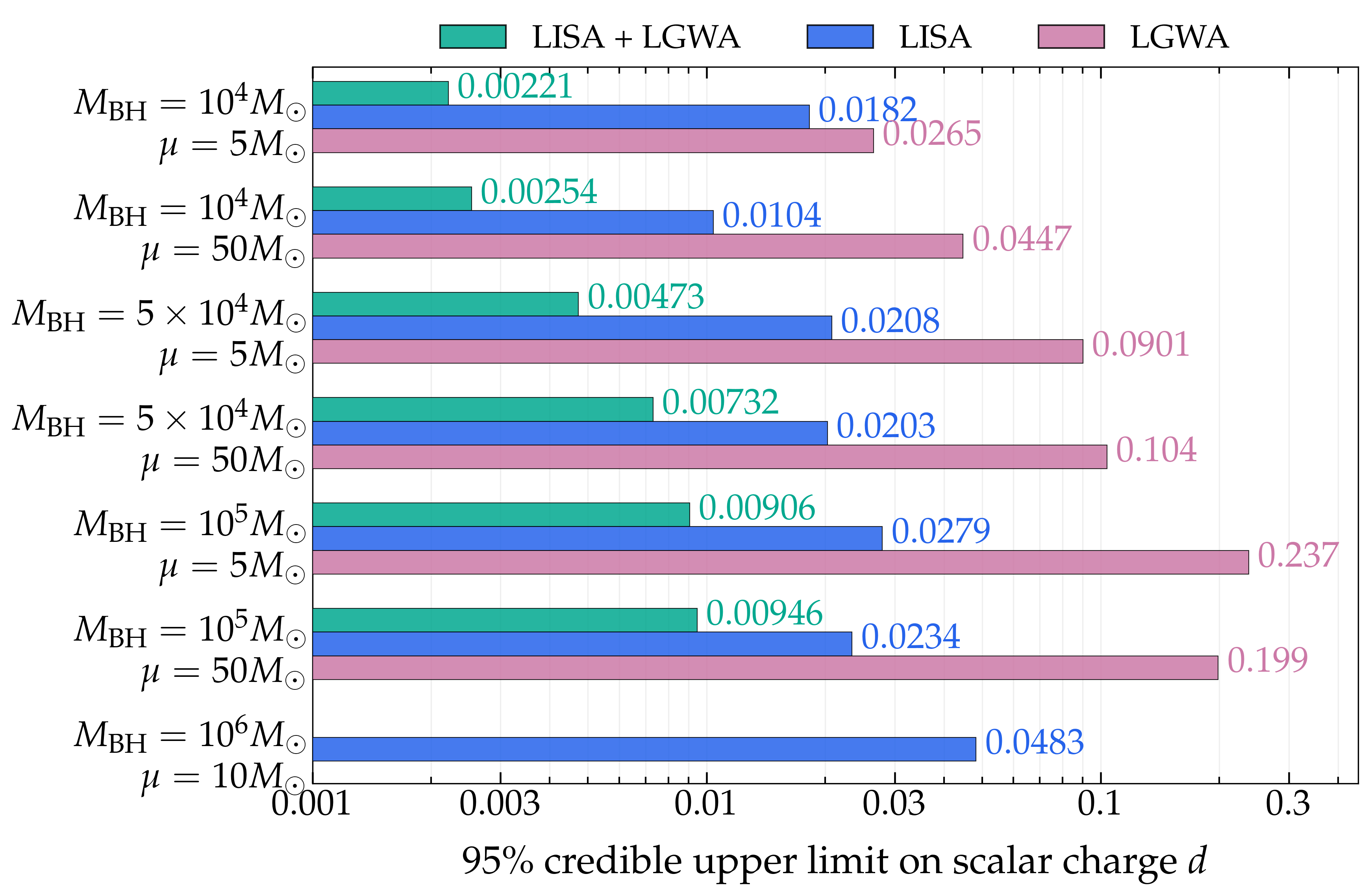}
   \caption{
95\% credible upper limits on the scalar charge $d$
for the six binary configurations listed in
Tab.~\ref{tab:configurations}.
The LISA observation covers one year of the earlier
inspiral, while the LGWA observation covers the
final day before plunge.
The injected signals are generated assuming GR,
with $d=0$, and recovered using the scalar-charge
model.
The upper limits are obtained by reweighting the
posterior samples to impose a uniform prior on $d$.
Blue, pink, and green bars correspond to LISA
alone, LGWA alone, and their joint analysis,
respectively.
For comparison, we also include a representative
EMRI with $(M_{\rm BH},\mu)=(10^6,10)\,M_\odot$,
primary BH spin $a/M_{\rm BH}=0.95$, and
$\mathrm{SNR}_{\rm LISA}=50$ over one year of
observation before plunge.
All component masses are expressed in the detector
frame.
}
    \label{fig:figure_5}
\end{figure}

Figure~\ref{fig:figure_5} shows the 95\% credible
upper limits on the scalar charge $d$ for the six
binary configurations, comparing LISA alone, LGWA
alone, and their combination.
These limits are obtained by reweighting the
posterior samples to impose a uniform prior on
$d$, as described in App.~\ref{app:MCMC_setting}.
The joint LISA--LGWA analysis improves upon the
LISA-only bounds by factors of approximately
two to eight, depending on the binary configuration.

For all six configurations, LISA alone provides
tighter bounds on $d$ than LGWA alone.
The tightest joint constraint is obtained for the
$(M_{\rm BH},\mu)=(10^4,5)\,M_\odot$ binary,
for which the 95\% credible upper limit improves
from $d<0.0182$ with LISA alone and $d<0.0265$
with LGWA alone to $d<0.00221$ in the joint analysis.

The joint constraints on $d$ exhibit a clear
dependence on the primary BH mass.
The tightest bounds are obtained for systems with
$M_{\rm BH}=10^4\,M_\odot$ and progressively weaken
as the primary mass increases to $10^5\,M_\odot$.
This trend reflects, in part, the different
orbital regions covered by the observations.
As discussed in Sec.~\ref{sec:source_selection},
systems with less massive primaries are observed
by LISA at larger dimensionless orbital
separations, where scalar radiation contributes
a larger fraction of the total energy flux for
a given nonzero scalar charge.
Differences in the LGWA SNR and in the parameter
correlations across the binary configurations
also contribute to the observed mass dependence.

The dependence of the constraints on the secondary
mass is less pronounced and differs between the
LISA-only and LGWA-only analyses.
At fixed primary mass, the joint analysis yields
tighter bounds for systems with $\mu=5\,M_\odot$
than for those with $\mu=50\,M_\odot$.

As a reference, Figure~\ref{fig:figure_5} also
shows the LISA-only constraint for a representative
EMRI with $(M_{\rm BH},\mu)=(10^6,10)\,M_\odot$,
$a/M_{\rm BH}=0.95$, and
$\mathrm{SNR}_{\rm LISA}=50$.
The corresponding 95\% credible upper limit,
$d<0.0483$, is consistent with previous
constraints obtained for EMRIs~\cite{Speri:2024qak}.
The tighter bounds obtained for the configurations
considered here highlight the potential of
multiband observations of intermediate-mass-ratio
binaries for testing scalar extensions of GR.

%-----------------------------------------------------------
\subsection{Implications for scalar Gauss--Bonnet gravity}
\label{subsec:gauss_bonnet_constraints}
%-----------------------------------------------------------
We use the posterior distributions obtained with
LISA alone, LGWA alone, and their combination to
derive constraints on the coupling constant of
shift-symmetric scalar GB gravity.
Within this theory, the interaction term in
the action of Eq.~\eqref{action} takes the form
\begin{equation}
\alpha S_{\rm c}
=
\frac{\alpha}{16\pi}
\int d^4x\,\sqrt{-g}\,\varphi\mathcal{G}\,,
\label{GBaction}
\end{equation}
where $\mathcal{G}
=R^{\alpha\beta\mu\nu}R_{\alpha\beta\mu\nu}
-4R^{\alpha\beta}R_{\alpha\beta}+R^2$
is the GB invariant and $\alpha$ is the coupling
constant, with dimensions of length squared
in geometrized units
~\cite{Sotiriou_2014,Sotiriou_2014_example}.
At leading order, the relation between the scalar charge and the GB coupling length scale is given by
\begin{equation}
    \sqrt{\alpha}
    = \mu_{\rm src}\sqrt{2d}
    = \sqrt{2}\,\frac{\mu}{1+z}\Lambda^{1/4}\,,
\label{eq:gauss_bonnet_coupling_const}
\end{equation}
where $\mu_{\rm src}=\mu/(1+z)$ is the source-frame
mass of the secondary BH, with $\mu$ denoting its
detector-frame mass.

We derive the posterior distribution of
$\sqrt{\alpha}$ from the joint posterior samples
of $\mu$, $\Lambda$, and $D_L$, retaining only
samples with $\Lambda>0$.
For each sample, we compute the redshift from
the luminosity distance using the adopted
cosmology and convert the secondary mass to
the source frame\footnote{As discussed, e.g., in Refs.~\cite{espositofarese2003scalartensortheoriescosmology}, theories with a dimensionful
coupling do not significantly aﬀect the cosmological model, and
thus the relation between cosmological distance and redshift can
be assumed to be that predicted by GR.}.
We then reweight the samples using the Jacobian
of the transformation in
Eq.~\eqref{eq:gauss_bonnet_coupling_const},
corresponding to a prior uniform in
$\sqrt{\alpha}$ at fixed $\mu$ and $D_L$,
as described in App.~\ref{app:MCMC_setting}.
The 95\% credible upper limits are computed
from the resulting weighted posterior distribution,
preserving the correlations among $\mu$,
$\Lambda$, and $D_L$.

Equation~\eqref{eq:gauss_bonnet_coupling_const}
shows that, for a fixed scalar charge, the
corresponding GB coupling length scale increases
with the source-frame secondary mass. We therefore focus on the three configurations
with detector-frame secondary mass
$\mu=5\,M_\odot$.
The strongest constraint is obtained from the
joint analysis of the
$(M_{\rm BH},\mu)=(10^4,5)\,M_\odot$ binary,
yielding a 95\% credible upper limit
$\sqrt{\alpha}<0.451\,{\rm km}$.
\begin{figure}
    \centering
    \includegraphics[width=\linewidth]{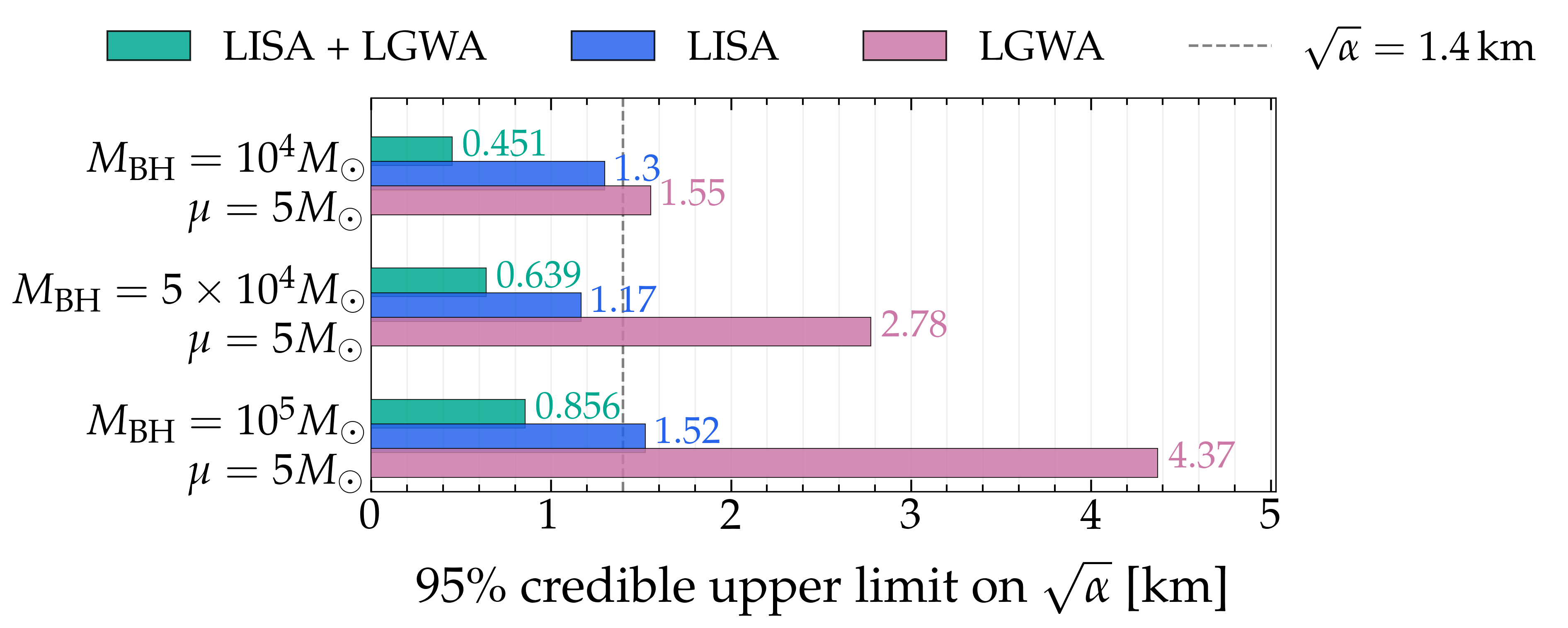}
    \caption{
95\% credible upper limits on the GB coupling
length scale $\sqrt{\alpha}$ for the three
binary configurations with detector-frame
secondary mass $\mu=5\,M_\odot$ listed in
Tab.~\ref{tab:configurations}.
The LISA observation covers one year of the earlier
inspiral, while the LGWA observation covers the
final day before plunge.
The injected signals are generated assuming GR,
with $d=0$, and recovered using the scalar-charge
model.
The upper limits on $\sqrt{\alpha}$ are obtained
by transforming and reweighting the joint posterior
samples of $\mu$, $\Lambda$, and $D_L$, accounting
for the conversion to source-frame masses and
adopting a uniform prior on $\sqrt{\alpha}$.
Blue, pink, and green bars correspond to LISA
alone, LGWA alone, and their joint analysis,
respectively.
The gray dashed line indicates the reference
upper limit $\sqrt{\alpha}<1.4\,{\rm km}$
inferred from observations of GW230529
~\cite{Abac_2024,gao2024constraintseinsteindilationgaussbonnetgravityelectric,S_nger_2026}.
}
    \label{fig:figure_6}
\end{figure}
Figure~\ref{fig:figure_6} compares the constraints
obtained with LISA alone, LGWA alone, and their
combination.
The relative constraining power of the three
observational scenarios follows the same trend
as that found for the scalar charge in
Sec.~\ref{subsec:scalar_charge_constraints}.
LGWA alone provides the weakest constraints,
while the joint analysis yields the tightest
bounds, improving upon those obtained with LISA
alone by factors of approximately two to three.
The joint constraints weaken as the primary BH
mass increases, with upper limits of
$\sqrt{\alpha}<0.639\,{\rm km}$ for
$M_{\rm BH}=5\times10^4\,M_\odot$ and
$\sqrt{\alpha}<0.856\,{\rm km}$ for
$M_{\rm BH}=10^5\,M_\odot$.

For comparison, we also show in
Fig.~\ref{fig:figure_6} the reference upper limit
$\sqrt{\alpha}<1.4\,{\rm km}$ inferred from
observations of GW230529
~\cite{Abac_2024,gao2024constraintseinsteindilationgaussbonnetgravityelectric,S_nger_2026}.
For the most favorable configuration, the
joint LISA--LGWA analysis yields a bound
approximately three times tighter than
this reference constraint.

%-----------------------------------------------------------
\section{Conclusions and outlook}\label{sec:discussion}
%-----------------------------------------------------------
Asymmetric compact binaries are promising sources
for multiband GW observations and precision tests
of fundamental physics~\cite{2017PhRvD..95j3012B,
2022LRR....25....4A}.
In this work, we have investigated the potential
of combining observations in the millihertz and
decihertz bands to test GR in theories featuring
additional massless scalar fields nonminimally
coupled to gravity.
Our analysis employs fully relativistic,
self-force-based waveform models at adiabatic
order, in which deviations from GR are
parametrized by the scalar charge of the
secondary.
We consider LISA and LGWA, a proposed lunar
observatory, as representative detectors
operating in these frequency bands.

Our results show that joint LISA--LGWA observations
can yield constraints on the scalar charge up
to eight times tighter than those obtained with
LISA alone.
The different correlation structures of the
LISA and LGWA posteriors reduce the degeneracies
between the scalar charge and the intrinsic
binary parameters, particularly the component
masses and primary BH spin.
Among the configurations considered, the
strongest constraints are obtained for
$(M_{\rm BH},\mu)=(10^4,5)\,M_\odot$,
with a 95\% credible upper limit of
$d<0.00221$.
Interpreting these results within shift-symmetric
scalar GB gravity and adopting a uniform prior
on the coupling length scale $\sqrt{\alpha}$,
we obtain a 95\% credible upper limit of
$\sqrt{\alpha}<0.451\,{\rm km}$, approximately
three times tighter than the reference bound
inferred from GW230529.
These results illustrate how observations of
different stages of the inspiral provide
complementary information on the binary parameters.

Our analysis relies on several simplifying
assumptions.
First, we adopt relatively narrow priors centered
on the injected values of some intrinsic binary
parameters.
Although these priors are broader than the
resulting posterior distributions, our study
focuses on parameter estimation for previously
identified sources rather than on searches
over the full parameter space.
Second, we assume that the GW frequency at
the end of the LISA observation and the relative
timing of the LISA and LGWA observations are known.
These assumptions allow us to determine the
initial orbital separations for both observations
from the sampled intrinsic parameters.
Finally, we adopt the zero-noise approximation
for both detectors, removing the dependence
of the inferred posteriors on individual noise
realizations.

We further assume that LISA and LGWA are
operational during their respective observation
windows, allowing the same binary to be observed
at different stages of its evolution.
The feasibility of such multiband observations
depends on the mission timelines and the ability
to associate signals detected in different
frequency bands with the same astrophysical
source.
Our results should therefore be regarded as
a prospective assessment of the scientific
potential of joint millihertz--decihertz
observations.

We restrict our analysis to circular equatorial
orbits as a first step toward investigating
multiband observations of more generic systems.
More generic EMRIs and IMRIs can exhibit
nonzero eccentricities and orbital inclinations,
introducing additional orbital parameters
and a richer harmonic structure
~\cite{Gliorio:2026yvh}.
The additional harmonics may help reduce
degeneracies among the source parameters
and improve their measurement precision
~\cite{Speri:2024qak}.

A further limitation concerns the accuracy of
the adopted waveform models, which describe
the orbital evolution at adiabatic order and
terminate before the transition to plunge.
Post-adiabatic corrections become increasingly
important as the mass ratio increases, and
their inclusion is necessary to assess the
accuracy of waveform models across the
EMRI and IMRI regimes.
Including these contributions would improve
the waveform accuracy and potentially enhance
the reconstruction of the source parameters
by incorporating additional information
about the binary dynamics~\cite{burke2024accuracyrequirementsassessingimportance, Spiers:2023cva}. In particular, neglecting first-post-adiabatic gravitational corrections can introduce significant biases in the intrinsic binary parameters, even
in configurations for which the inferred scalar
charge is not significantly biased~\cite{Barsanti:2026ulr}.

Beyond the leading-order description,
incorporating the spin and finite-size effects
of the secondary would also provide opportunities
to probe its internal structure and multipolar
properties~\cite{Mathews:2025txc,
Piovano_2020, Lestingi:2026ufn,Rahman:2026qho}. 
Modeling the transition to plunge
~\cite{Ori_2000} and extending the waveforms
through merger would enable a more complete
assessment of detectability and parameter
estimation in the IMRI regime.

Further developments in waveform modeling
would also facilitate the extension of our
multiband parameter estimation analysis to
ground-based detectors, since some asymmetric
binaries evolve from millihertz frequencies
to the hertz band and beyond.
As shown in Fig.~\ref{fig:figure_1}, including
ET extends the region of parameter space
accessible to GW observations toward lower
primary BH masses. For some of these systems, higher-frequency
harmonics can enter the ET band several hours
before plunge, whereas the dominant quadrupolar
mode, when accessible, enters the band only
during the final stages of the inspiral. ET could therefore complement observations at
lower frequencies by probing a later stage of
the inspiral, characterized by a more rapid
frequency evolution.

\begin{figure}
\centering
\includegraphics[width=0.9\linewidth]{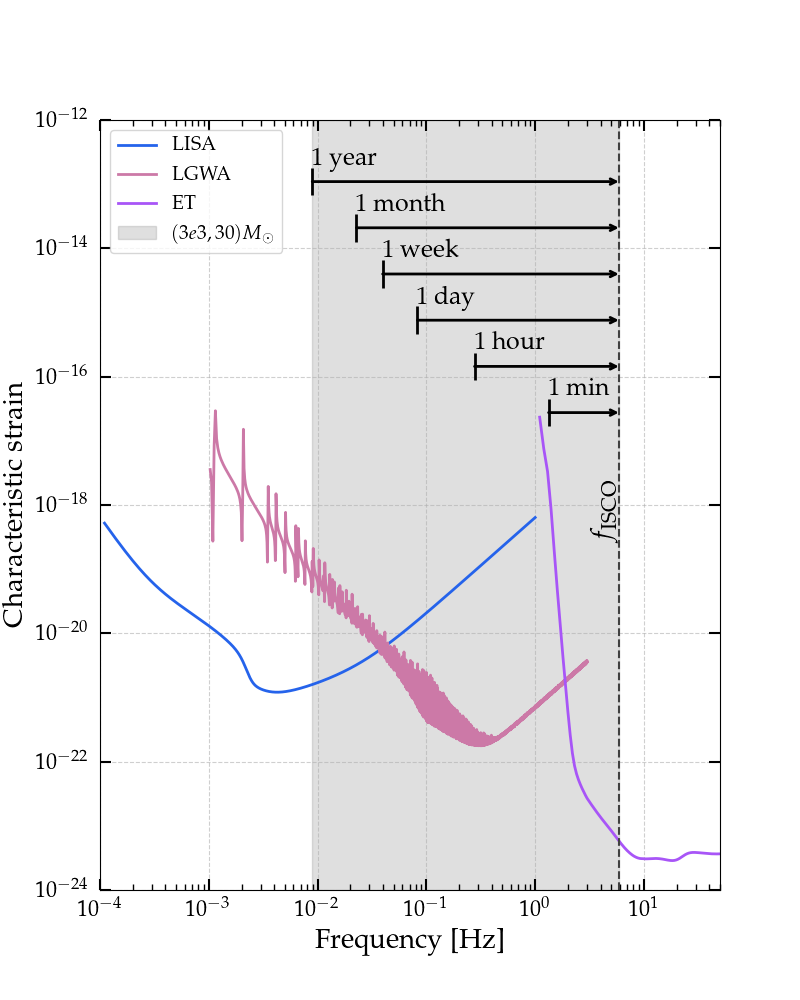}
\caption{
Characteristic noise strains,
$h_n(f)=\sqrt{fS_n(f)}$, where $S_n(f)$
is the strain-equivalent noise PSD, for
LISA (blue dashed curve), LGWA (pink solid
curve), and ET (purple), together with the
frequency evolution of the dominant
$(\ell,m)=(2,2)$ GW mode for a representative
IMRI with
$(M_{\rm BH},\mu)=(3\times10^3,30)\,M_\odot$
and dimensionless primary BH spin
$a/M_{\rm BH}=0.95$.
The component masses are expressed in the
detector frame.
The shaded region indicates the frequency range
swept by the $(2,2)$ mode during the final year
of inspiral before plunge, while the horizontal
arrows indicate the frequency intervals swept
during shorter periods preceding plunge.
All intervals terminate at the quadrupolar GW
frequency at the ISCO,
$f_{\rm ISCO}=2f_\phi^{\rm ISCO}$, marked by
the vertical dashed line, where
$f_\phi^{\rm ISCO}$ is the azimuthal orbital
frequency at the ISCO.
Higher harmonics, not shown in the figure,
can enter the ET band earlier than the dominant
quadrupolar mode.
}
\label{fig:figure_7}
\end{figure}

To illustrate the potential of observations
across the three frequency bands,
Figure~\ref{fig:figure_7} extends the comparison
presented in Fig.~\ref{fig:figure_2} to include
ET, considering a representative IMRI with
$(M_{\rm BH},\mu)=(3\times10^3,30)\,M_\odot$.
The figure shows the frequency evolution of
the dominant $(\ell,m)=(2,2)$ mode across the
sensitivity bands of the three detectors. The characteristic inspiral timescales vary
substantially across the three frequency bands:
while the binary evolves over years at
millihertz frequencies, only approximately one
minute elapses between the entry of the dominant
quadrupolar mode into the ET band and plunge. Higher harmonics, not shown in the figure, can
extend the observable portion of the inspiral
and become particularly important for systems
with more massive primaries, for which the
dominant mode may remain below the ET lower
frequency cutoff throughout the inspiral
(see App.~\ref{app:SNR}).

These developments will help establish the full
potential of multiband observations of asymmetric
compact binaries for precision tests of gravity
and the exploration of additional fundamental fields.

\acknowledgments
S. G. is particularly grateful to Lavinia Paiella for the many insightful discussions on IMRIs and multiband analyses.
S.G. is supported by 
ERC Starting Grant No.~945155--GWmining, 
Cariplo Foundation Grant No.~2021-0555, 
Italian-French University (UIF/UFI) Grant No.~2025-C3-386,
MUR Grant ``Progetto Dipartimenti di Eccellenza 2023-2027'' (BiCoQ),
and the INFN TEONGRAV initiative.
Computational resources were provided by CINECA through allocations granted by INFN and by the High Performance Computing (HPC) Linux Cluster at the INFN Laboratori Nazionali del Gran Sasso (LNGS).
T.S.  acknowledges partial support from the STFC Consolidated Grants no. ST/X000672/1, ST/V005596/1 and UKRI2492.
L. S. is supported by the European Space Agency Research Fellowship Programme.
This project has received funding from the 
European Union’s Horizon Europe research 
and innovation programme under the Marie 
Sklodowska-Curie Staﬀ Exchanges grant agreement 
No. 101299389 (STRONG). This work is supported by ERC grant EMRIWaveforms (DOI: \href{https://doi.org/10.3030/101200625}{10.3030/101200625}). This publication has emanated from research conducted with the financial support of Research Ireland under grant number 22/RS-URF-R/3825.

\appendix
%-----------------------------------------------------------
\section{Harmonic selection and SNR accumulation}
\label{app:SNR}
%-----------------------------------------------------------

In this Appendix, we describe the procedure used
to select the harmonic content and the observation
windows for the SNR calculations presented in
Sec.~\ref{sec:SNR_study}. The selection depends on the frequency range covered by each detector. For LISA and LGWA, the upper frequency limit
may require the exclusion of higher multipoles
or the termination of the waveform before
the ISCO.
For ET, the lower frequency cutoff determines
which harmonics contribute to the accumulated SNR.

We generate the waveforms using the FEW framework,
considering GW harmonic modes with multipole
indices $2\leq\ell\leq10$ and azimuthal indices
$|m|\leq\ell$.
We refer to the set of modes with the same
multipole index $\ell$ as an $\ell$ multiplet.
For circular equatorial inspirals, the GW frequencies are given by
\begin{equation}
f_{\ell m}=|m|f_\phi,
\end{equation}
where $f_\phi$ is the azimuthal orbital frequency
and $f_{\ell m}$ denotes the absolute frequency
of the $(\ell,m)$ mode.

%-----------------------------------------------------------
\subsection{Frequency restrictions for LISA and LGWA}
%-----------------------------------------------------------

For both LISA and LGWA, we consider a one-year
observation ending either at the ISCO or at
an earlier frequency cutoff if the final
stages of the inspiral extend beyond the
adopted detector bandwidth.
For the detectability analysis presented in
Sec.~\ref{sec:SNR_study}, we adopt upper
frequency limits of
$f_{\rm max}^{\rm LISA}=1\,{\rm Hz}$ and
$f_{\rm max}^{\rm LGWA}=3\,{\rm Hz}$.
To account for the detector bandwidth, we
apply the harmonic selection criterion to
entire multiplets.
For each multiplet, we use the $(\ell,\ell)$
mode as a reference, since it reaches the
highest frequency, $f_{\ell\ell}=\ell f_\phi$. A multiplet is retained only if this frequency remains below the detector upper frequency limit, $f_{\rm max}$, throughout the waveform evolution. This prescription may discard modes with $|m|<\ell$ whose frequencies still lie within the detector bandwidth. However, these modes are generally subdominant, and the adopted criterion provides a simple way to restrict the harmonic content without applying separate frequency cuts to individual modes.

Depending on the orbital frequency reached at the ISCO, $f_\phi^{\rm ISCO}$, three regimes can be distinguished.

If the highest-frequency harmonic available
in FEW satisfies
$10f_\phi^{\rm ISCO}\leq f_{\rm max}$,
all multiplets with $2\leq\ell\leq10$ are
compatible with the adopted detector bandwidth.
No additional restriction on the harmonic
content is therefore required, and the modes
are selected according to the accuracy
criterion implemented in FEW.
We fix the mode selection threshold to
$\epsilon=10^{-5}$.
Smaller values of $\epsilon$ generally result
in a larger number of retained harmonics and
a more accurate representation of the signal.
The waveform evolution extends to the ISCO.

If
$2f_\phi^{\rm ISCO}\leq f_{\rm max}
<10f_\phi^{\rm ISCO}$,
the dominant quadrupolar mode remains below
or at the upper frequency limit, while some
higher-frequency harmonics exceed it before
the ISCO.
The waveform evolution can therefore extend
to the ISCO, provided that the harmonic
content is appropriately restricted. In this case, we restrict the harmonic
content to multiplets satisfying
\begin{equation}
\ell f_\phi^{\rm ISCO}\leq f_{\rm max}.
\end{equation}

Finally, if
$2f_\phi^{\rm ISCO}>f_{\rm max}$,
even the dominant quadrupolar mode exceeds
the upper frequency limit before the ISCO.
We therefore restrict the waveform to the
$\ell=2$ multiplet and terminate its evolution
when
\begin{equation}
2f_\phi=f_{\rm max}.
\end{equation}
The remaining portion of the inspiral,
between this frequency cutoff and the ISCO,
is excluded from the SNR calculation.
The one-year observation therefore ends
at the frequency cutoff rather than at
the ISCO.

These three regimes correspond to different
regions of the parameter space spanned by
the primary BH mass and redshift. For the configurations considered in
Sec.~\ref{sec:SNR_study}, with source-frame
secondary mass $\mu=10\,M_\odot$ and
$a/M_{\rm BH}=0.95$, the full harmonic range
up to $\ell=10$ is compatible with the adopted
detector bandwidth for source-frame primary
masses above approximately
$3\times10^4\,M_\odot$ in LGWA and
$10^5\,M_\odot$ in LISA at low redshift.
For lower primary masses, multiplets with
progressively smaller values of $\ell$ must
be excluded. 

Termination of the waveform before the ISCO
is required only for the lowest primary masses.
At low redshift, this occurs for
$M_{\rm BH}\lesssim6\times10^3\,M_\odot$
in LGWA and
$M_{\rm BH}\lesssim1.5\times10^4\,M_\odot$
in LISA.
Across the configurations considered here,
the maximum duration of the excluded portion
of the inspiral is approximately $16\,{\rm s}$
for LGWA and $350\,{\rm s}$ for LISA.
These mass thresholds decrease with increasing
redshift, reflecting the corresponding decrease
in the observed GW frequencies.

%-----------------------------------------------------------
\subsection{Frequency coverage for ET}
%-----------------------------------------------------------

For ET, we adopt a frequency range of
$1\,{\rm Hz}\leq f\leq10^4\,{\rm Hz}$
for the SNR calculation.
For the binaries considered here, the inspiral
reaches the ISCO before any harmonic exceeds
the adopted upper frequency limit.
The relevant restriction is therefore imposed
by the lower frequency cutoff,
$f_{\rm min}^{\rm ET}=1\,{\rm Hz}$.
Only frequencies above or at this cutoff
contribute to the accumulated SNR.

For the configurations considered in
Sec.~\ref{sec:SNR_study}, with
$\mu=10\,M_\odot$ and $a/M_{\rm BH}=0.95$,
the dominant quadrupolar mode reaches
the ET band for
$M_{\rm BH}\lesssim1.8\times10^4\,M_\odot$
at low redshift.
In this regime, at least the highest-frequency
mode of each multiplet with $2\leq\ell\leq10$
can reach the ET band before or at the ISCO.
An individual harmonic can contribute to
the SNR only over the portion of its evolution
for which $|m|f_\phi\geq f_{\rm min}^{\rm ET}$.

As the primary mass or redshift increases,
the observed GW frequencies decrease, and
progressively higher multipoles are required
to reach the detector band.
We define $\ell_{\min}$ as the smallest
multipole index satisfying
\begin{equation}
\ell_{\min} f_\phi^{\rm ISCO}
\geq f_{\rm min}^{\rm ET}.
\end{equation}
Over the primary mass interval
$3\times10^3\,M_\odot\leq M_{\rm BH}
\leq5\times10^4\,M_\odot$,
$\ell_{\min}$ increases from $2$ to approximately
$6$ at low redshift, reaching higher values
as the redshift increases.
For sufficiently large primary masses or
redshifts, even the highest-frequency harmonic
available remains below the ET lower frequency
cutoff throughout the inspiral.

The waveform evolution extends to the ISCO,
while the beginning of the observation window
is determined by the entry of the
highest-frequency harmonic considered,
$(\ell,m)=(10,10)$, into the ET band.
For configurations in which at least one
harmonic reaches the ET band, the resulting
in-band inspiral duration ranges from
approximately seven hours for the lowest
primary masses to less than one hour for
more massive systems at low redshift.
For the configurations considered here,
these durations decrease further as the
redshift increases.

These intervals represent the time during
which at least one of the available harmonics
lies within the detector frequency band.
When the dominant $(2,2)$ mode reaches the
ET band, its entry occurs considerably later
than that of the higher-frequency harmonics,
resulting in a much shorter observation
window for the quadrupolar mode.
For sufficiently large primary masses or
redshifts, the dominant mode remains below
the lower frequency cutoff throughout the
inspiral.
The contribution of each harmonic to the
accumulated SNR depends on its amplitude,
frequency evolution, and the detector
sensitivity.
%-----------------------------------------------------------
\section{Scalar flux grid for MEW with STORM}
\label{app:scalar_flux_grid}
%-----------------------------------------------------------
%

In this Appendix, we describe the generation and interpolation of the scalar energy flux grid used for circular equatorial inspirals in our analysis. Individual mode fluxes are computed using STORM~\cite{Gliorio:2026yvh}, a \texttt{C++} code designed for the efficient evaluation of scalar fluxes. The resulting grid is implemented and publicly released in MEW~\cite{MEW_zenodo}.
Throughout this Appendix, all scalar energy fluxes
are computed for unit scalar charge and are
normalized by the square of the mass ratio,
$q^2=(\mu/M_{\rm BH})^2$.
The scalar energy flux entering the orbital evolution
is obtained by restoring this normalization factor.

\subsection{Grid construction}

To construct the scalar flux grid, we follow the procedure
outlined in App.~B of Ref.~\cite{Chapman-Bird:2025xtd},
adapted to circular equatorial EMRIs. Throughout this
Appendix, we use $a$ and $p$ as shorthand for the
dimensionless quantities $a/M_{\rm BH}$ and $p/M_{\rm BH}$,
respectively.

The grid domain is divided into two regions: an inner
region (Region A) and an outer region (Region B).
Region A is compact in the radial coordinate $p$ and is
designed to densely sample flux data near the separatrix,
where the flux varies rapidly. Region B spans a broader
range of $p$, providing sufficient resolution in the
weak-field region.

For circular equatorial orbits, we fix the orbital
eccentricity to $e=0$ and the inclination parameter
to $x_I=\cos\theta_{\rm inc}=1$, where
$\theta_{\rm inc}$ is the orbital inclination angle.
Retrograde orbits are represented by negative
values of $a$. The resulting grid spans the ranges
$p\in[p_{\rm sep} (a) +0.001,200]$ and
$a\in[-0.999,0.999]$, where $p_{\rm sep}(a)$ denotes
the dimensionless semilatus rectum at the separatrix.

Each region is mapped onto a rectilinear grid using
transformed coordinates that allow the flux data to be
uniformly sampled and subsequently interpolated.
The spin coordinate is defined as
\begin{equation}
\zeta(a) =
\frac{
(1-a)^{1/3}-(1-a_{\rm max})^{1/3}
}{
(1-a_{\rm min})^{1/3}-(1-a_{\rm max})^{1/3}
}\ ,
\end{equation}
where $a_{\rm min}=-0.999$ and $a_{\rm max}=0.999$.

For the radial coordinate, we introduce
$\Delta p=p-p_{\rm sep}(a)$ and employ different
transformations in the two regions.

In Region A, which covers
$\Delta p\in[0.001,9.001]$, we define
\begin{equation}
u =
\frac{
\ln(\Delta p+C_p)-C_\Delta
}{
\ln 2
}\ ,
\end{equation}
where $C_p=8.999$ and $C_\Delta=\ln 9$.

In Region B, which extends from
$p=p_{\rm sep}(a)+9.001$ to $p_{\rm max}=200$,
we instead introduce
\begin{equation}
U =
\frac{
(\Delta p_{\rm min}^{B})^{-1/2}
-(\Delta p)^{-1/2}
}{
(\Delta p_{\rm min}^{B})^{-1/2}
-(p_{\rm max}-p_{\rm sep}(a))^{-1/2}
}\ ,
\end{equation}
where $\Delta p_{\rm min}^{B}=9.001$.

These transformations map each region onto a
rectangular domain with coordinates in $[0,1]$.
The logarithmic transformation in Region A provides
greater resolution near the separatrix, while the
inverse square-root transformation in Region B
accounts for the weaker radial dependence of the
fluxes at large orbital separations.
The fluxes are sampled on uniformly spaced grids
in the transformed coordinates, with
$(N_\zeta^A,N_u^A)=(66,129)$ points in Region A
and $(N_\zeta^B,N_U^B)=(66,66)$ points in
Region B.
\subsection{Flux computation}

The scalar energy fluxes through the horizon and
at infinity, $\dot{E}_{\rm hor}$ and
$\dot{E}_{\infty}$, respectively, are computed by
summing contributions from individual modes labeled
by $(\ell,m)$. For each grid point $(a,p)$, we start
with the lowest radiative multipole, $\ell=1$, and
progressively include higher multipoles until the
prescribed convergence criterion is satisfied.

For each $\ell$, we compute the contributions
from modes with $m=1,\ldots,\ell$, since the
$m=0$ modes do not contribute to the energy flux.
Exploiting the symmetry properties of circular
equatorial orbits, the contributions from
negative-$m$ modes are accounted for by doubling
those of the corresponding positive-$m$ modes,
yielding
\begin{equation}
    \dot{E}_{\rm hor}^{(\ell)}
    = 2\sum_{m=1}^{\ell}\dot{E}_{\rm hor}^{\ell m}\,,
    \qquad
    \dot{E}_{\infty}^{(\ell)}
    = 2\sum_{m=1}^{\ell}\dot{E}_{\infty}^{\ell m}\,.
\end{equation}
The sum is performed first over $m$ and then
over $\ell$. The convergence of the multipolar
sum is assessed separately for the horizon and
infinity fluxes using the criterion
\begin{equation}
    \left|
    \frac{\dot{E}_{j}^{(\ell)}}
    {\displaystyle\sum_{\ell'=1}^{\ell}
    \dot{E}_{j}^{(\ell')}}
    \right| < 10^{-8}\,,
    \qquad j\in\{{\rm hor},\infty\}\,.
\end{equation}
The total scalar energy flux is then obtained as
\begin{equation}
    \dot{E}_{\rm total}
    = \dot{E}_{\rm hor}+\dot{E}_{\infty}\,.
\end{equation}

%-----------------------------------------------------------
\subsection{Grid interpolation}
%-----------------------------------------------------------

Once the fluxes have been computed over the two
grids, they are interpolated to allow evaluation
at arbitrary points $(a,p)$ within the grid domain.
The orbital parameters are first mapped onto the
transformed coordinates $(\zeta,u)$ or $(\zeta,U)$,
depending on the radial region.

To improve numerical stability, particularly at
large $p$ where the flux decreases rapidly, we
subtract the leading-order post-Newtonian (PN)
contribution,
\begin{equation}
    \dot{E}_{\rm PN}=\frac{1}{12\,p^4}\,,
\end{equation}
and multiply the residual by $p^6$, defining
\begin{equation}
    \dot{E}_{\rm rescaled}
    =
    p^6\left(\dot{E}_{\rm total}
    -\dot{E}_{\rm PN}\right)\,.
\end{equation}
Bicubic spline interpolants of
$\dot{E}_{\rm rescaled}$ are constructed
independently for Region A and Region B,
denoted by $\dot{E}_{\rm interp}^{A}(\zeta,u)$
and $\dot{E}_{\rm interp}^{B}(\zeta,U)$,
respectively.

Finally, the total scalar flux is recovered
by inverting the rescaling,
\begin{equation}
\dot{E}_{\rm total}(a,p)
=
\dot{E}_{\rm PN}(p)
+
\frac{1}{p^6}
\begin{cases}
    \dot{E}_{\rm interp}^{A}(\zeta,u),
    & \Delta p < 9.001\,,\\
    \dot{E}_{\rm interp}^{B}(\zeta,U),
    & \Delta p \geq 9.001\,.
\end{cases}
\end{equation}

%-----------------------------------------------------------
\section{Waveform generation with MEW}
\label{app:waveform_generation}
%-----------------------------------------------------------
In this Appendix, we describe the procedure used to generate the waveforms employed in the Bayesian analysis. For each proposed point in parameter space, a waveform is generated in the time domain using the MEW framework, which is built on FEW.

%-----------------------------------------------------------
\subsection{Waveform parameters and harmonic selection}
%-----------------------------------------------------------

For the circular equatorial inspirals
considered here, the GR waveform generated
with FEW is specified by the
parameter vector
\begin{equation}
\boldsymbol{\theta}_{\rm FEW}
=
\bigg(
M_{\rm BH},\mu,
\frac{a}{M_{\rm BH}},
\frac{p_0}{M_{\rm BH}},
D_L,\theta_S,\phi_S,\theta_K,\phi_K,
\Phi_{\phi0}
\bigg).
\end{equation}
Here, $M_{\rm BH}$ and $\mu$ denote the masses of the primary and secondary compact objects, respectively, $a/M_{\rm BH}$ is the dimensionless spin of the primary BH, and $p_0/M_{\rm BH}$ specifies the initial semilatus rectum. The luminosity distance is denoted by $D_L$, while $(\theta_S,\phi_S)$ specify the source sky location and $(\theta_K,\phi_K)$ describe the orientation of the primary BH spin. Finally, $\Phi_{\phi0}$ denotes the initial azimuthal orbital phase. In the Bayesian analysis, the component masses entering the waveform generator are expressed in the detector frame, following the convention introduced in Sec.~\ref{sec:source_selection}. 

The MEW framework extends this parameter set by introducing the additional beyond-GR parameter
\begin{equation}
\Lambda \equiv d^2,
\end{equation}
where $d$ is the scalar charge carried by the secondary compact object. The complete parameter vector is therefore
\begin{equation}
\boldsymbol{\theta}_{\rm MEW}
=
\left(\boldsymbol{\theta}_{\rm FEW},\Lambda\right).
\end{equation}
In the limit $\Lambda=0$, the scalar contribution vanishes and MEW reduces to the corresponding vacuum GR waveform generated by FEW.

The waveform generation requires, in addition to the intrinsic and extrinsic binary
parameters, the specification of the observation time, the time sampling interval
$dt$, and a selection threshold parameter used to determine the number of
harmonic modes retained in the waveform. 
For all the configurations considered
in this work, we fix the mode selection threshold of FEW to $\epsilon=10^{-5}$. Following Ref.~\cite{Chapman-Bird:2025xtd},
we adopt this threshold to obtain an accurate
harmonic representation of the signal while
limiting the computational cost of waveform
generation.
The waveform generator then automatically selects
the harmonics according to this threshold.

The only exception concerns the LGWA waveform generation for the
$M_{\rm BH}=10^4\,M_\odot$ configurations. At the highest orbital frequencies reached
during the LGWA observation, the highest-frequency
modes of multiplets with $\ell\geq4$ extend
beyond the upper frequency limit adopted for
LGWA. We therefore restrict the waveform
to the $\ell=2$ and $\ell=3$ multiplets over the full LGWA observation for these
systems. 
For these configurations, the LISA and LGWA waveform
representations therefore retain different sets of
harmonics, while describing the same underlying binary
evolution and source parameters. The restriction to the $\ell=2$ and $\ell=3$
multiplets in the LGWA analysis is applied
consistently to both the injected and recovery waveforms,
and consequently to the likelihood evaluation.
Our LGWA analysis is therefore performed within
this truncated harmonic model.

%-----------------------------------------------------------
\subsection{Waveform generation for LISA}
\label{app:waveform_LISA}
%-----------------------------------------------------------

For LISA, we adopt a sampling interval
$dt=3\,{\rm s}$, corresponding to a Nyquist
frequency
\begin{equation}
f_{\rm Nyq}=\frac{1}{2dt}=\frac{1}{6}\,{\rm Hz}.
\end{equation}
The upper frequency limit of the LISA analysis band
is set to $f_{\rm LISA}^{\max}=1\,{\rm Hz}$.
Since the waveform includes harmonics up to
$m_{\max}=10$, the maximum GW frequency considered
at a given orbital configuration is
\begin{equation}
f_{\rm GW}^{\max}=m_{\max}f_\phi=10f_\phi.
\end{equation}
We therefore define the effective frequency cutoff as
\begin{equation}
f_{\rm cutoff}=
\min\left(f_{\rm Nyq},f_{\rm LISA}^{\max}\right).
\end{equation}
For the adopted sampling interval, the Nyquist
frequency provides the more restrictive condition.
We therefore fix the GW frequency of the dominant
quadrupolar mode at the end of the LISA observation
to
\begin{equation}
f_{22}^{\rm final,LISA}
=
\frac{2}{m_{\max}}f_{\rm cutoff}
=
\frac{2}{10}f_{\rm cutoff}.
\end{equation}
For each set of sampled intrinsic parameters,
the corresponding final orbital separation
$p_{\rm final}^{\rm LISA}/M_{\rm BH}$ is determined
using the relation between the azimuthal orbital
frequency and the semilatus rectum for circular
equatorial Kerr orbits.

The initial orbital separation
$p_0^{\rm LISA}/M_{\rm BH}$ is then obtained by
integrating the orbital evolution backward from
$p_{\rm final}^{\rm LISA}/M_{\rm BH}$ over the
evolution time $T_{\rm evol}$, which is set to
one year for the injected signals and varied
during parameter estimation.

Extending the waveform to higher frequencies would
require a smaller sampling interval, substantially
increasing the computational cost of waveform
generation, particularly for the long duration of
the LISA observations considered here.

To assess the impact of the adopted LISA cutoff,
we extend the waveforms up to the upper frequency
limit of the LISA analysis band,
$f_{\rm LISA}^{\max}=1\,{\rm Hz}$, using a smaller
sampling interval of $dt=0.5\,{\rm s}$.
For each configuration, we keep the initial orbital
separation $p_0^{\rm LISA}/M_{\rm BH}$ and luminosity
distance $D_L$ unchanged with respect to the reference
analysis, for which $\mathrm{SNR}_{\rm LISA}=50$.

For $M_{\rm BH}=10^4\,M_\odot$, the resulting SNRs
are 51.66 and 50.54 for $\mu=5\,M_\odot$ and
$50\,M_\odot$, respectively.
The corresponding values are 50.41 and 51.01 for
$M_{\rm BH}=5\times10^4\,M_\odot$, and 50.33 and
50.70 for $M_{\rm BH}=10^5\,M_\odot$.
In all cases, the relative increase in SNR remains
below $3.4\%$, supporting the frequency cutoff
adopted in Sec.~\ref{sec:source_selection}.

%-----------------------------------------------------------
\subsection{Waveform generation for LGWA}
\label{app:waveform_LGWA}
%-----------------------------------------------------------

For LGWA, the injected waveform covers the final
day of inspiral before plunge.
To construct the corresponding recovery waveforms,
we assume that the time interval between the end
of the LISA observation and the beginning of the
LGWA observation,
\begin{equation}
\Delta t_{\rm obs}=\Delta T-1\,{\rm day},
\end{equation}
is known and fixed throughout parameter estimation,
where $\Delta T$ is evaluated for the injected
configuration and reported in
Tab.~\ref{tab:configurations}.

For each set of sampled intrinsic parameters,
we determine the initial orbital separation
$p_0^{\rm LGWA}/M_{\rm BH}$ by evolving the
trajectory from $p_{\rm final}^{\rm LISA}/M_{\rm BH}$
over this interval.
For overlapping observations,
$\Delta t_{\rm obs}<0$, the trajectory is integrated
backward.
Starting from $p_0^{\rm LGWA}/M_{\rm BH}$,
the binary is then evolved over the one-day
LGWA observation.

The sampling interval is chosen such that the
corresponding Nyquist frequency is sufficiently high
to resolve the highest GW frequency reached by
the harmonics retained in the waveform,
\begin{equation}
f_{\rm Nyq}=\frac{1}{2dt}>f_{\rm GW}^{\max}.
\end{equation}
We adopt $dt=0.05\,{\rm s}$, $0.1\,{\rm s}$,
and $0.25\,{\rm s}$ for systems with
$M_{\rm BH}=10^4\,M_\odot$,
$5\times10^4\,M_\odot$, and
$10^5\,M_\odot$, respectively.
These choices provide sufficient temporal resolution
for the retained harmonics while avoiding unnecessary
computational costs.
They are also consistent with the instrumental
bandwidth of the proposed LGWA design, for which
a sampling interval of $dt=0.05\,{\rm s}$ is
considered~\cite{LGWA:2020mma}.

To assess the impact of restricting the LGWA
observation to the final day of inspiral, we
compare the SNR accumulated during this interval
with that accumulated during the preceding month,
ending at the beginning of the final day.

For the $(M_{\rm BH},\mu)=(10^4,5)\,M_\odot$
configuration, which yields the largest LGWA
SNR among the systems considered, the final
day contributes an SNR of approximately $181$,
whereas the preceding month contributes only
an SNR of approximately $3$.
For the $(M_{\rm BH},\mu)=(10^5,50)\,M_\odot$
configuration, which yields the lowest LGWA
SNR in our sample, the corresponding values
are approximately $31$ and $0.01$, respectively.

For both configurations, the additional SNR
contributed by the earlier inspiral is negligible,
supporting our choice of the final day as the
LGWA observation window.

%-----------------------------------------------------------
\section{The LGWA detector response}
\label{app:detector_response}
%-----------------------------------------------------------

The waveforms employed in this work are generated using the FEW framework, which provides the GW strain in the Solar System barycentric (SSB) frame.  To model the response of future detectors, these waveforms must be projected onto the detector frame.

For LISA, we employ the response implemented in \texttt{fastlisaresponse}~\cite{Katz_2022}, which accounts for the orbital motion of the constellation and maps the SSB waveform onto the TDI observables used in the analysis.

The LGWA response is constructed by projecting the SSB waveform onto the detector frame accounting for the evolution of the detector position and orientation over time. The ephemerides describing the motion of the Moon, as well as the corresponding detector orientation vectors, are expressed in a reference frame aligned with the International Celestial Reference System (ICRS). Therefore, the source geometry provided by FEW must first be transformed from
barycentric ecliptic coordinates to the ICRS. The detector tensor is then constructed according to the geometry of the specific instrument, and the detector motion is accounted for by evaluating the waveform at the corresponding retarded time through interpolation. In the following, we describe these three steps.

\begin{figure}
    \centering
    \begin{minipage}{0.9\linewidth}
        \centering
        \includegraphics[width=\linewidth]{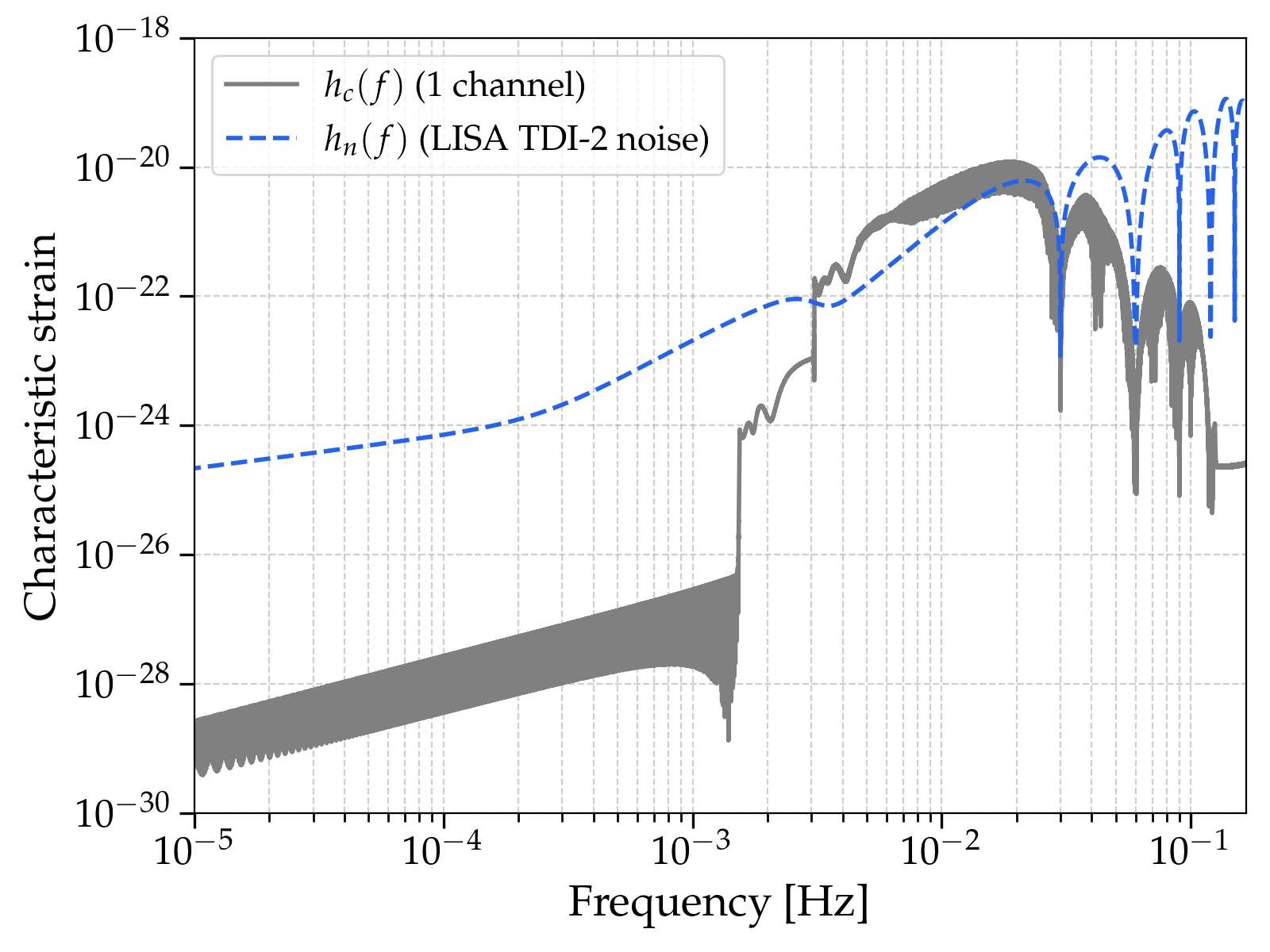}
    \end{minipage}

    \vspace{0.5cm}

    \begin{minipage}{0.9\linewidth}
        \centering
        \includegraphics[width=\linewidth]{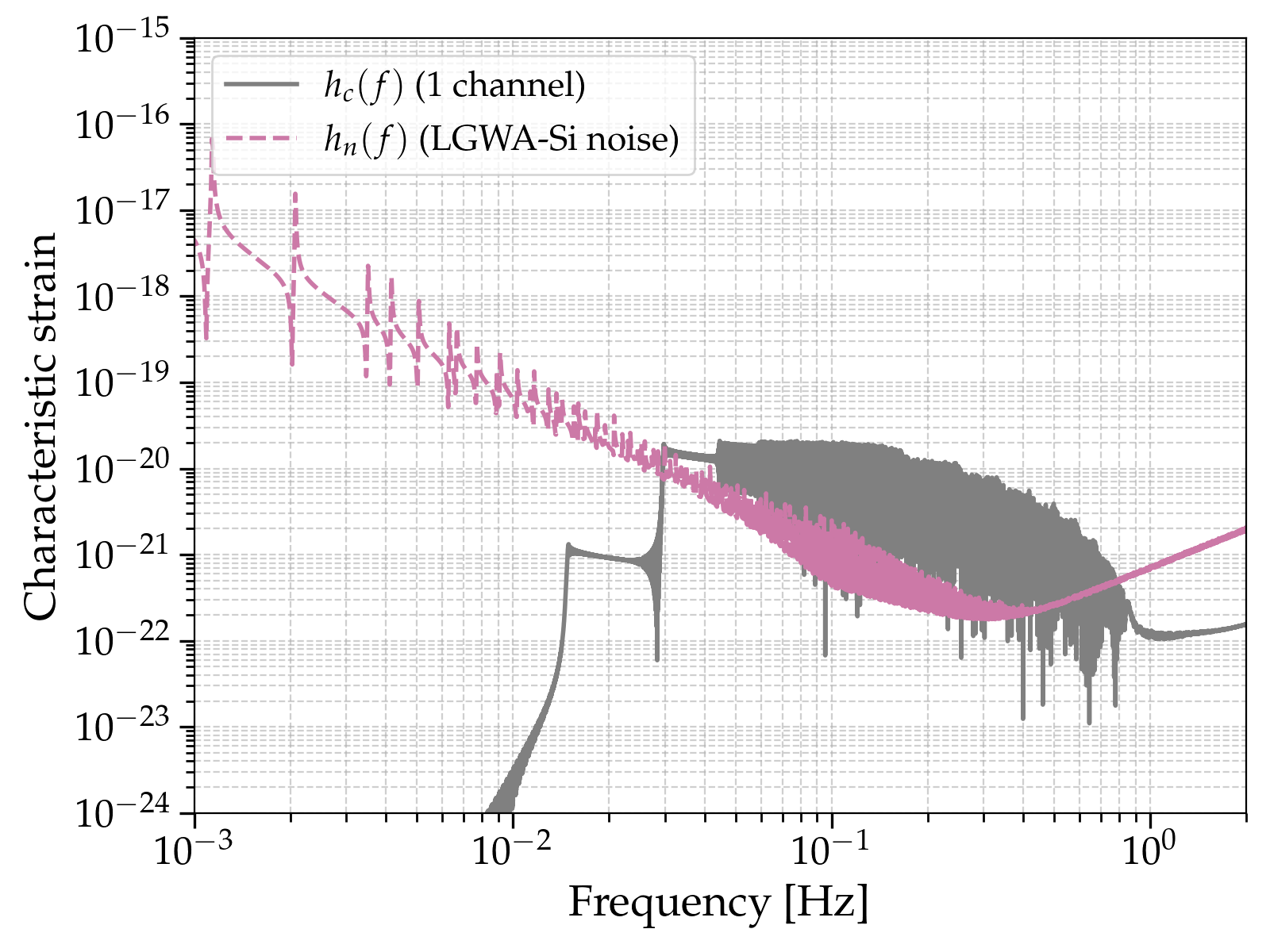}
    \end{minipage}
    \caption{
Gravitational waveform from an asymmetric binary with
$(M_{\rm BH},\mu)=(10^5,50)\,M_\odot$
and primary BH spin $a/M_{\rm BH}=0.95$,
projected onto the LISA and LGWA detector responses.
The upper panel shows the waveform in the
LISA TDI $A$ channel over one year of the
earlier inspiral, while the lower panel
shows the waveform in the LGWA $x$ channel
during the final day before plunge.
The gray curves show the characteristic
strain of the detector-projected waveforms,
while the blue and pink dashed curves
represent the corresponding characteristic
noise strains for LISA and LGWA, respectively.
}
    \label{fig:lisa_lgwa_waveform_response}
\end{figure}

Examples of the resulting detector-projected waveforms for an asymmetric binary observed by LISA and LGWA  are shown in Fig.~\ref{fig:lisa_lgwa_waveform_response}.

\subsection{Transformation to the ICRS frame}

The source geometry provided by FEW is specified in barycentric ecliptic coordinates through the sky location ($\theta_S,\phi_S$) and the orientation of the massive BH spin ($\theta_K,\phi_K$). 
To compute the LGWA detector response, we express these directions in the ICRS. Both reference frames are centered at the SSB, but differ in the orientation of their coordinate axes\footnote{The barycentric ecliptic frame is defined with respect to the Earth's orbital plane, while the ICRS is approximately aligned with the Earth's mean equatorial plane at J2000.}.

The source sky position, parametrized in FEW by the spherical polar angles $(\theta_S,\phi_S)$, is expressed in terms of ecliptic longitude and latitude as
\begin{equation}
\lambda_S=\phi_S,\qquad
\beta_S=\frac{\pi}{2}-\theta_S,
\end{equation}
while the spin direction is similarly expressed as
\begin{equation}
\lambda_K=\phi_K,\qquad
\beta_K=\frac{\pi}{2}-\theta_K.
\end{equation}

The pairs $(\lambda_S,\beta_S)$ and $(\lambda_K,\beta_K)$ are then independently transformed from the barycentric mean ecliptic frame to the ICRS, yielding the equatorial coordinates $(\alpha_S,\delta_S)$ and $(\alpha_K,\delta_K)$ for the source position and spin orientation, respectively. The corresponding unit vectors are
\begin{equation}
\hat{R}=
(\cos\delta_S\cos\alpha_S,
\cos\delta_S\sin\alpha_S,
\sin\delta_S),
\end{equation}
and
\begin{equation}
\hat{S}=
(\cos\delta_K\cos\alpha_K,
\cos\delta_K\sin\alpha_K,
\sin\delta_K).
\end{equation}
In the following, we denote the source right ascension and declination simply by $(\alpha,\delta)\equiv(\alpha_S,\delta_S)$.

To define the polarization angle, we introduce an orthonormal basis in the plane perpendicular to the source direction $\hat{R}$, corresponding to the plane transverse to the GW propagation direction. Since the orientation of this basis is not uniquely determined, we fix it by choosing the local north direction $\hat e_\delta$ along the projection of the ICRS $z$ axis onto this plane. The second basis vector $\hat e_\alpha$ is chosen perpendicular to $\hat e_\delta$, pointing toward increasing right ascension (local east). The resulting basis vectors are
\begin{equation}
\hat{e}_{\alpha}
=
(-\sin\alpha,
\cos\alpha,
0),
\end{equation}
and
\begin{equation}
\hat{e}_{\delta}
=
(-\sin\delta\cos\alpha,
-\sin\delta\sin\alpha,
\cos\delta).
\end{equation}

The spin direction is then projected onto the plane orthogonal to the source direction $\hat R$,
\begin{equation}
\hat{S}_{\perp}
=
\frac{
\hat{S}-(\hat{S}\cdot\hat{R})\hat{R}
}{
\left|\hat{S}-(\hat{S}\cdot\hat{R})\hat{R}\right|
}.
\end{equation}
The polarization angle is defined by the orientation of the projected spin vector with respect to the local sky basis and is given by
\begin{equation}
\psi=
{\rm atan2}\left(
\hat{S}_\perp \cdot \hat{e}_{\alpha},
\hat{S}_\perp \cdot \hat{e}_{\delta}
\right).
\end{equation}
The quantities ($\alpha,\delta,\psi$) are subsequently used to construct the polarization basis vectors and the antenna pattern functions for LGWA detector response.

\subsection{Detector tensor and antenna response}
The GW strain is described in terms of the polarization tensors
\begin{equation}
h_{ij}(t)=h_+(t)e^+_{ij}+h_\times(t)e^\times_{ij},
\end{equation}
where
\begin{equation}
e^+_{ij}=u_i u_j-v_i v_j,
\end{equation}
and
\begin{equation}
e^\times_{ij}=u_i v_j+v_i u_j.
\end{equation}
The vectors $\hat u$ and $\hat v$ form an orthonormal basis in the plane perpendicular to the GW propagation direction and are obtained by rotating the local sky basis $(\hat e_\alpha,\hat e_\delta)$, introduced in the previous subsection, by an angle determined by the polarization angle $\psi$.

The LGWA response is implemented following the formalism of Ref.~\cite{Tissino:2026skt}. In this framework, the detector output is obtained by contracting the GW strain tensor with the detector response tensor,
\begin{equation}
s(t)=h_{ij}(t)D^{ij}(t),
\end{equation}
where, for a single LGWA seismometer channel, the response tensor is approximated as
\begin{equation}
D^{ij}(t)=n^i(t)b^j(t).
\end{equation}
Here, $\hat n(t)$ is the normal vector to the lunar surface at the detector location, while $\hat b(t)$ denotes the direction of a given horizontal measurement channel on the lunar surface. LGWA measures the differential horizontal displacement along two independent directions, corresponding to two measurement channels. We therefore consider two detector tensors associated with the two horizontal directions $\hat x(t)$ and $\hat y(t)$,
\begin{equation}
D_x^{ij}(t)=n^i(t)x^j(t),
\end{equation}
\begin{equation}
D_y^{ij}(t)=n^i(t)y^j(t).
\end{equation}
Since the Moon moves with respect to the ICRS frame and rotates during the observation, the surface normal vector and the horizontal channel directions depend on time.

To include the time dependence of the lunar detector geometry, we use the ephemerides and detector orientation data provided in the public repository associated with Ref.~\cite{Tissino:2026skt}. 
The LGWA detector location
is assumed to be fixed on the lunar surface at the geographical coordinates
\begin{equation}
\mathrm{latitude}_{\rm LGWA}=-85^\circ,
\qquad
\mathrm{longitude}_{\rm LGWA}=0^\circ .
\end{equation}
The lunar position vector $\mathbf r(t)$, expressed in the ICRS frame, as well as the orientation of the detector vectors, are provided on a fixed time grid. The latter are described through their spherical coordinates: the lunar surface normal vector $\hat n(t)$ is specified by $(\alpha_n,\delta_n)$, while the two horizontal measurement directions $\hat x(t)$ and $\hat y(t)$ are described by $(\alpha_x,\delta_x)$ and $(\alpha_y,\delta_y)$, respectively.

For a given FEW waveform, the lunar position and the angular coordinates defining the detector orientation are evaluated at the waveform sampling times through linear interpolation. The interpolated angular coordinates are subsequently converted into Cartesian unit vectors. For example, the surface normal is reconstructed as
\begin{equation}
\hat n(t)=
(\cos\delta_n\cos\alpha_n,
\cos\delta_n\sin\alpha_n,
\sin\delta_n),
\end{equation}
with analogous expressions for the two channel directions $\hat x(t)$ and $\hat y(t)$. 
These vectors describe how the detector geometry evolves with time and are required to compute the LGWA antenna response.

Using the polarization tensors defined above, the response of each LGWA channel can
be written as
\begin{equation}
h_b(t)=F^b_+(t)h_+(t)+F^b_\times(t)h_\times(t),
\end{equation}
where $b=x,y$ denotes the two horizontal measurement directions. The antenna pattern functions are obtained by explicitly contracting the detector tensor with the polarization tensors,
\begin{equation}
F^b_+(t)=
(\hat n(t)\cdot\hat u)
(\hat b(t)\cdot\hat u)
-
(\hat n(t)\cdot\hat v)
(\hat b(t)\cdot\hat v),
\end{equation}
\begin{equation}
F^b_\times(t)=
(\hat n(t)\cdot\hat u)
(\hat b(t)\cdot\hat v)
+
(\hat n(t)\cdot\hat v)
(\hat b(t)\cdot\hat u).
\end{equation}
In practice, these quantities are evaluated at each waveform time step and applied directly to the two FEW polarizations, yielding the projected waveform in strain units.

The physical displacement measured by LGWA also depends on the
frequency-dependent lunar response function $L(f)$, which relates the GW strain to the resulting lunar displacement. Following
Ref.~\cite{Tissino:2026skt}, we assume this response to be known and
described by the same fiducial model for both the signal and the
template. Under this assumption, $L(f)$ can be absorbed into the noise
PSD, defining the equivalent strain noise
\begin{equation}
S_h(f)=\frac{S_s(f)}{L^2(f)},
\end{equation}
where $S_s(f)$ is the displacement noise PSD,
expressed in units of ${\rm m}^2/{\rm Hz}$,
and $L(f)$ is the lunar displacement response
per unit GW strain, expressed in meters.
The resulting strain-equivalent noise PSD
$S_h(f)$ has units of ${\rm Hz}^{-1}$.

\subsection{Implementation of time delays}

The motion of the detector with respect to the SSB introduces a Rømer delay between the arrival of the GW at the
barycentric reference point and its arrival at the detector. Denoting
by $t_{\rm det}$ the detector time and by $t_{\rm SSB}$ the corresponding
time in the SSB frame, the two are related by
\begin{equation}
t_{\rm det}
=
t_{\rm SSB}
-
\frac{\hat{R}\cdot\mathbf{r}(t_{\rm det})}{c},
\end{equation}
where $\hat{R}$ is the unit vector pointing toward the source and
$\mathbf{r}(t_{\rm det})$ is the detector position vector with respect
to the SSB, both expressed in the ICRS frame.
Equivalently, defining
\begin{equation}
\Delta t(t_{\rm det})
=
\frac{\hat{R}\cdot\mathbf{r}(t_{\rm det})}{c},
\end{equation}
the waveform in the SSB frame must be evaluated at
\begin{equation}
t_{\rm SSB}
=
t_{\rm det}
+
\Delta t(t_{\rm det}).
\end{equation}
Since the FEW waveform is generated on a uniform time grid,
the waveform is evaluated at the shifted times $t_{\rm SSB}$ through
interpolation. To interpolate the complex waveform, we
decompose it into its amplitude and unwrapped
phase, which are interpolated separately
to avoid artificial discontinuities associated
with phase wrapping,
\begin{equation}
h(t)=A(t)e^{i\phi(t)},
\end{equation}
obtaining
\begin{equation}
A(t_{\rm SSB})={\rm Interp}\left[A(t)\right],
\qquad
\phi(t_{\rm SSB})={\rm Interp}\left[\phi(t)\right].
\end{equation}
The retarded waveform is then reconstructed as
\begin{equation}
h(t_{\rm SSB})=
A(t_{\rm SSB})e^{i\phi(t_{\rm SSB})}.
\end{equation}
The interpolation is performed using a linear scheme on the waveform time grid. 
This procedure provides a consistent treatment of
the detector motion for LGWA and allows the corresponding detector
responses to be evaluated at the correct arrival times.
%-----------------------------------------------------------
\section{Numerical implementation of the Bayesian analysis}
\label{app:MCMC_setting}
%-----------------------------------------------------------

This Appendix summarizes the numerical implementation of the Bayesian
parameter estimation analysis presented in Sec.~\ref{sec:methods}.
We describe the likelihood evaluation, the adopted priors, the sampling
strategy, and the convergence criteria employed for the MCMC exploration.

%-----------------------------------------------------------
\subsection{Likelihood evaluation}
%-----------------------------------------------------------

The likelihood is evaluated in the frequency domain. Before computing the
Fourier transforms, the time-domain waveforms are tapered using a Tukey window
with parameter $\alpha_{\rm Tukey} =0.005$ to reduce spectral leakage arising from the finite
observation time.

The detector PSDs are interpolated onto the waveform
frequency grids to ensure a consistent evaluation of
the noise-weighted inner products. The Fourier transforms, inner products, and
likelihood evaluations are accelerated through graphics processing
unit (GPU) parallelization using the
\texttt{CuPy} library. This implementation significantly reduces the
computational cost associated with the large number of waveform evaluations
required during the MCMC exploration.

%-----------------------------------------------------------
\subsection{Sampling parameters and priors}
%-----------------------------------------------------------
The priors adopted for the parameters \eqref{sampledparams} 
sampled by the MCMC in the Bayesian analysis are 
summarized in Tab.~\ref{tab:tab_priors}.
For the intrinsic parameters, we adopt uniform priors
over intervals centered on their injected values in
the sampled parameter space. This choice
is motivated by the goal of the analysis, which is to quantify parameter
uncertainties for a detected source rather than perform an agnostic search
over the full parameter space.

The angular parameters are sampled using isotropic priors. In particular,
uniform priors are adopted for $\cos\theta_S$ and $\cos\theta_K$, ensuring
an isotropic distribution of the source sky position and the primary BH spin orientation. 
The azimuthal angles $\phi_S$ and $\phi_K$ are
sampled uniformly over $[0,2\pi]$, while the
initial orbital phase $\Phi_{\phi0}$ is sampled
uniformly over $[0,\pi]$. 
Periodic boundary conditions are also 
imposed for the angular variables $\phi_S$, $\phi_K$, 
and $\Phi_{\phi0}$ in order to account for their
circular nature. The luminosity distance is assigned 
a power-law prior with slope -2 between 
$0.01$ and $10$ Gpc.

The beyond-GR parameter $\Lambda=d^2$ is sampled 
uniformly within $[-0.6,0.6]$. The choice of 
$\Lambda$ instead of the scalar charge $d$ avoids 
numerical issues related to sampling parameters 
that enter the waveform quadratically, and allows
the sampler to efficiently explore the region around the GR value
($\Lambda=0$). 

Although the MCMC sampling is performed with a uniform prior on $\Lambda$, the physical upper limits are derived by imposing uniform priors on the corresponding parameters through importance reweighting of the posterior samples. After restricting the samples to the physical domain $\Lambda>0$, we assign weights proportional to the Jacobian of the transformation from $\Lambda$ to the parameter of interest. For the scalar charge $d=\sqrt{\Lambda}$, the weights are given by
\begin{equation}
  w_d\propto\left|\frac{\partial d}{\partial\Lambda}\right|
=\frac{1}{2\sqrt{\Lambda}}.  
\end{equation}

For the GB coupling length scale,
$\sqrt{\alpha}=\sqrt{2}\,\mu\Lambda^{1/4}/(1+z)$,
where $z$ is determined from the sampled luminosity
distance $D_L$, we instead adopt weights proportional to
\begin{equation}
    w_{\sqrt{\alpha}}
    \propto
    \left.
    \frac{\partial\sqrt{\alpha}}{\partial\Lambda}
    \right|_{\mu,D_L}
    =
    \frac{\mu}{2\sqrt{2}(1+z)}
    \Lambda^{-3/4}\,,
\end{equation}
corresponding to a prior uniform in $\sqrt{\alpha}$
at fixed $\mu$ and $D_L$.
The 95\% credible upper limits are then computed
from the corresponding weighted posterior
distributions.

\begin{table}
\centering
\renewcommand{\arraystretch}{1.3}
\setlength{\tabcolsep}{10pt}
\begin{tabular}{cc}
\hline\hline
Parameter & Prior ($\delta=0.01$)\\
\hline\hline
$\ln\left(\frac{M_{\rm BH}}{M_\odot}\right)$
& Uniform[
$\ln(\frac{\bar{M}_{\rm BH}}{M_\odot})(1-\delta),
\ln(\frac{\bar{M}_{\rm BH}}{M_\odot})(1+\delta)$]
\\

$\ln\left(\frac{\mu}{M_\odot}\right)$
& Uniform[
$\ln\left(\frac{\bar{\mu}}{M_\odot}\right)(1-\delta),
\ln\left(\frac{\bar{\mu}}{M_\odot}\right)(1+\delta)$]
\\

$\frac{a}{M_{\rm BH}}$
& Uniform[$\left(\frac{\bar{a}}{\bar M_{\rm BH}}\right)(1-\delta),\left(\frac{\bar{a}}{\bar M_{\rm BH}}\right)(1+\delta)$]
\\

$T_{\rm evol}$ [yr]
& Uniform[$\bar{T}_{\rm evol}(1-\delta),
\bar{T}_{\rm evol}(1+\delta)$]
\\

$D_L$ [Gpc]
& PowerLaw[$0.01,10$]
\\

$\cos\theta_S$
& Uniform[$-0.99999,0.99999$]
\\

$\phi_S$
& Uniform[$0,2\pi$]
\\

$\cos\theta_K$
& Uniform[$-0.99999,0.99999$]
\\

$\phi_K$
& Uniform[$0,2\pi$]
\\

$\Phi_{\phi0}$
& Uniform[$0,\pi$]
\\

$\Lambda$
& Uniform[$-0.6,0.6$]
\\
\hline\hline
\end{tabular}

\caption{
Prior distributions adopted for the sampled parameters
in the Bayesian analysis.
The priors on the intrinsic parameters of the GR waveform model are centered
on their injected values in the sampled parameter space,
with bounds obtained by multiplying the corresponding
injected values by $(1\pm\delta)$, where $\delta=0.01$.
The remaining parameters follow the distributions
specified in the table.
}
\label{tab:tab_priors}
\end{table}

%-----------------------------------------------------------
\subsection{Walker initialization}
%-----------------------------------------------------------
The posterior distribution is explored using the ensemble
sampler implemented in the \texttt{Eryn} package.
The number of sampled parameters is $n_{\rm dim}=10$
for the GR recovery and $n_{\rm dim}=11$ for the
scalar charge recovery.

We generally use an ensemble of
$n_{\rm walkers}=2n_{\rm dim}$ walkers.
The exception is the scalar charge recovery performed
with LISA alone, for which we increase the ensemble size
to $n_{\rm walkers}=50$ to improve the exploration of
the broader and more strongly correlated posterior.

Since the aim of the present analysis is parameter estimation around a known
injected signal, rather than a blind search over the full prior volume, the
walkers are initialized in the vicinity of the injected parameters. We adopt
two different initialization strategies depending on the observational
configuration, reflecting the different degree to which the intrinsic
parameters are constrained.

For the LGWA-only and joint LISA--LGWA analyses, where the posterior is
sufficiently narrow that a local initialization efficiently populates the
relevant high-likelihood region, the walkers are initialized through small
independent Gaussian perturbations around the injected values. For the intrinsic parameters, the perturbation scale is set to
$\epsilon_{\rm int}=10^{-8}$. Denoting generically by
$X\in\{M_{\rm BH},\mu,a/M_{\rm BH},T_{\rm evol}\}$ one of the intrinsic parameters, the initial
position of walker $w$ is drawn as
\begin{equation}
    X_w = X_{\rm inj}
    \left(1+\epsilon_{\rm int}\,\xi_{X,w}\right),
\end{equation}
where $\xi_{X,w}$ is an independent standard normal variate. 
For the masses, the sampled variables are subsequently
expressed as
$\ln(M_{{\rm BH},w}/M_\odot)$ and
$\ln(\mu_w/M_\odot)$.

For the extrinsic parameters, we use a larger perturbation scale, $\epsilon_{\rm ext}=10^{-7}$,
which is applied to the luminosity distance, the source sky-position and spin-orientation angles, and the initial azimuthal phase. For the angular variables, the
perturbation is applied to the corresponding angle before transforming to the
sampled cosine coordinate. 

For an injection with $\Lambda=0$, the initial values of the beyond-GR
parameter are drawn from a Gaussian distribution centered on the injected
value,
\begin{equation}
    \Lambda_w\sim
    \mathcal{N}(0,\sigma_{\Lambda,\rm init}^2)\,,
    \qquad
    \sigma_{\Lambda,\rm init}=10^{-8}\,.
\end{equation}
This allows the initial ensemble to span both positive and negative values
around the GR injection.

For the LISA-only analyses, this local and approximately factorized
initialization was found to be inefficient. The LISA posterior exhibits
substantially broader and more strongly correlated intrinsic directions, and
an ensemble initialized extremely close to the injection requires a long
transient phase to expand along the corresponding degeneracy directions. We
therefore adopt a correlated initialization based on an empirical covariance
matrix estimated from a preliminary run of 5000 iterations using a
mixture of Stretch and DIME moves, with probabilities $0.7$ and $0.3$,
respectively. 
From the second half of this preliminary chain, corresponding to
iterations $2500$--$5000$, we construct the covariance matrix
\begin{equation}
    \mathbf{C}_{\rm ref}
    =
    {\rm Cov}\!\left(\boldsymbol{\theta}\right).
\end{equation}
The walkers of the production run are then drawn from the multivariate
Gaussian distribution
\begin{equation}
    \boldsymbol{\theta}_w
    \sim
    \mathcal{N}
    \left(
    \boldsymbol{\theta}_{\rm inj},
    \alpha_{\rm start}^2\,\mathbf{C}_{\rm ref}
    \right),
\end{equation}
with
\begin{equation}
    \alpha_{\rm start}=0.2.
\end{equation}
Thus, the ensemble remains centered on the injected signal, while its initial
spread inherits the relative scales and, importantly, the correlation
directions inferred from the preliminary run. The factor
$\alpha_{\rm start}$ controls only the overall size of the initial ensemble:
each principal direction of $\mathbf{C}_{\rm ref}$ is initialized with a
standard deviation equal to $0.2$ times that measured in the reference chain.
Before fixing $\alpha_{\rm start}=0.2$, we verified that the initial points
remain in a region of appreciable likelihood by testing several values of
$\alpha_{\rm start}$. This correlated initialization substantially reduces the
initial expansion transient observed when all walkers are placed in an
extremely narrow cloud around the injection and it preserves the known
injected solution as the center of the ensemble. The preliminary chain is used
only to determine the scale and orientation of the initial walker distribution and
the posterior itself is sampled independently by the subsequent production
run.

%-----------------------------------------------------------
\subsection{MCMC proposal moves}
%-----------------------------------------------------------

The proposal scheme is chosen according to the observational configuration.
We consider three types of proposal moves: a Stretch move~\cite{Foreman_Mackey_2013}, a DIME move~\cite{boehl2022mcmc}, and an
adaptive multivariate Gaussian move. While all three proposal moves are employed in the standard
sampling configuration, we adopt a different strategy for
the scalar charge recovery performed with LISA alone, as discussed below.

The Stretch move is an ensemble proposal in which the position of a walker is
updated using the position of another walker in the ensemble. This type of
proposal is particularly effective in the presence of anisotropic posterior
distributions and provides a robust baseline for the exploration of correlated
parameter spaces.

The DIME move provides complementary, more non-local proposals by exploiting
information from the ensemble of walkers. In our analysis, this move is
particularly useful for exploring extended degeneracy directions, since it can
generate larger displacements that are more difficult to obtain with purely
local proposals.

For the standard analyses, we additionally employ an
adaptive multivariate Gaussian move. Its covariance
matrix is estimated from the samples accumulated during the run and is updated
every
\begin{equation}
    \Delta N_{\rm it}=1000
\end{equation}
iterations. Denoting by $\{\boldsymbol{\theta}\}$ the samples retained for the
covariance estimate, we construct
\begin{equation}
    \mathbf{C}
    =
    {\rm Cov}\!\left(\{\boldsymbol{\theta}\}\right)
    + \epsilon\,\mathbf{I},
\end{equation}
where $\epsilon$ is a small regularization parameter introduced for numerical
stability. Updating $\mathbf{C}$ during the sampling allows the Gaussian
proposal to progressively adjust its characteristic scales and correlation
directions to the geometry of the posterior.

The Gaussian move is implemented in the adaptive Metropolis mode. In
addition to the covariance information, the proposal accounts explicitly for
the periodicity of the angular parameters. We also employ a blocked Gibbs
scheme in which the parameters are divided into an intrinsic sector,
\begin{equation}
    \boldsymbol{\theta}_{\rm int}
    =
    \left\{
    \ln\left(\frac{M_{\rm BH}}{M_\odot}\right),\,
    \ln\left(\frac{\mu}{M_\odot}\right),\,
    a/M_{\rm BH},\,
    T_{\rm evol},\,
    \Lambda
    \right\},
\end{equation}
and an extrinsic sector,
\begin{equation}
    \boldsymbol{\theta}_{\rm ext}
    =
    \left\{
    D_L,\,
    \cos\theta_S,\,
    \phi_S,\,
    \cos\theta_K,\,
    \phi_K,\,
    \Phi_{\phi_0}
    \right\}.
\end{equation}
This separation allows the proposal to treat the strongly correlated
intrinsic parameters independently from the extrinsic ones.

An additional parameter, referred to as the \texttt{factor}, controls the
rescaling of the Gaussian proposal relative to the scale determined by the
empirical covariance matrix. For a value $f>1$, the proposal scale is allowed
to vary over a broad range around its nominal value, with multiplicative
factors extending from $1/f$ to $f$. In the LGWA-only and joint LISA--LGWA
analyses, we use \texttt{factor}$=100$.

We adopt two different proposal strategies depending on the detector
configuration.

For the standard analyses, the intrinsic parameters are
tightly constrained and the posterior can be efficiently explored with the
following scheme. During the first $5000$ iterations we employ only
the Stretch and DIME moves, with probabilities
\begin{equation}
    p_{\rm Stretch}=0.7,
    \qquad
    p_{\rm DIME}=0.3.
\end{equation}
These initial iterations allow the ensemble to populate the relevant
region in which the likelihood is large before introducing the proposal constructed from the covariance matrix.
After this initial stage, the covariance matrix is recomputed every
$1000$ iterations and the sampler uses the mixture
\begin{equation}
    p_{\rm Stretch}=0.4,
    \qquad
    p_{\rm Gaussian}=0.4,
    \qquad
    p_{\rm DIME}=0.2.
\end{equation}

The analysis performed with LISA alone in the beyond-GR framework requires a different proposal strategy. As discussed
above, the corresponding posterior is substantially broader in the intrinsic
sector and exhibits strong correlations among
$\ln(M_{\rm BH}/M_\odot)$,
$\ln(\mu/M_\odot)$,
$a/M_{\rm BH}$,
$T_{\rm evol}$, and $\Lambda$. We found that, for
these configurations, the most efficient exploration is obtained without the
adaptive Gaussian proposal, using instead a mixture of Stretch and DIME moves
throughout the run,
\begin{equation}
    p_{\rm Stretch}=0.7,
    \qquad
    p_{\rm DIME}=0.3.
\end{equation}
In addition, the number of walkers is increased from $22$ to $50$. The larger
ensemble provides a denser sampling of the strongly correlated posterior
geometry and improves the efficiency of the proposals that use information from the ensemble,
particularly along the extended intrinsic degeneracy directions. We found
that this combination provides a more stable exploration of the LISA-only
posterior than proposal schemes including the adaptive Gaussian move.

%-----------------------------------------------------------
\subsection{Convergence diagnostics}
%-----------------------------------------------------------

Convergence is monitored throughout the sampling using the integrated
autocorrelation time of each sampled parameter. After every block of
$\Delta N_{\rm it}=1000$ iterations, the accumulated chains are analyzed after
discarding the first $10\%$ of the samples as burn-in.
The autocorrelation time $\tau_i$ associated with the $i$-th sampled parameter provides an estimate of the number of MCMC iterations required to obtain an effectively independent sample of that parameter. Large values of $\tau_i$ therefore indicate slow
exploration of the corresponding posterior direction.

We estimate the autocorrelation times using the tools provided by the
\texttt{emcee} package~\cite{Foreman_Mackey_2013}. As a practical convergence criterion, we require
\begin{equation}
    N_{\rm samp} > 50\,\tau_i
\end{equation}
for every sampled parameter, where $N_{\rm samp}$ denotes the number of
iterations remaining after discarding the initial samples and entering the autocorrelation analysis. Equivalently,
each chain must contain at least approximately $50$ autocorrelation times for
all parameters.

Once the convergence requirement is satisfied for all sampled parameters, an
additional $1000$ iterations are performed before terminating the run. The resulting chains are then used to construct the one- and two-dimensional
marginalized posterior distributions and the corresponding credible intervals.

%-----------------------------------------------------------
\section{Additional parameter estimation results}
\label{app:full_posterior_distributions}
%-----------------------------------------------------------

In this Appendix, we complement the results presented
in Sec.~\ref{sec:results} by showing the posterior
distributions for the full set of sampled parameters.
The main text focuses primarily on the
subset of intrinsic parameters
$\{M_{\rm BH},\mu,a/M_{\rm BH},\Lambda\}$,
which are particularly relevant for
interpreting the scalar-charge constraints and are therefore most relevant for
understanding the differences in measurement precision
between single-detector and multiband analyses.

\begin{figure*} 
    \centering
    \includegraphics[width=\textwidth]{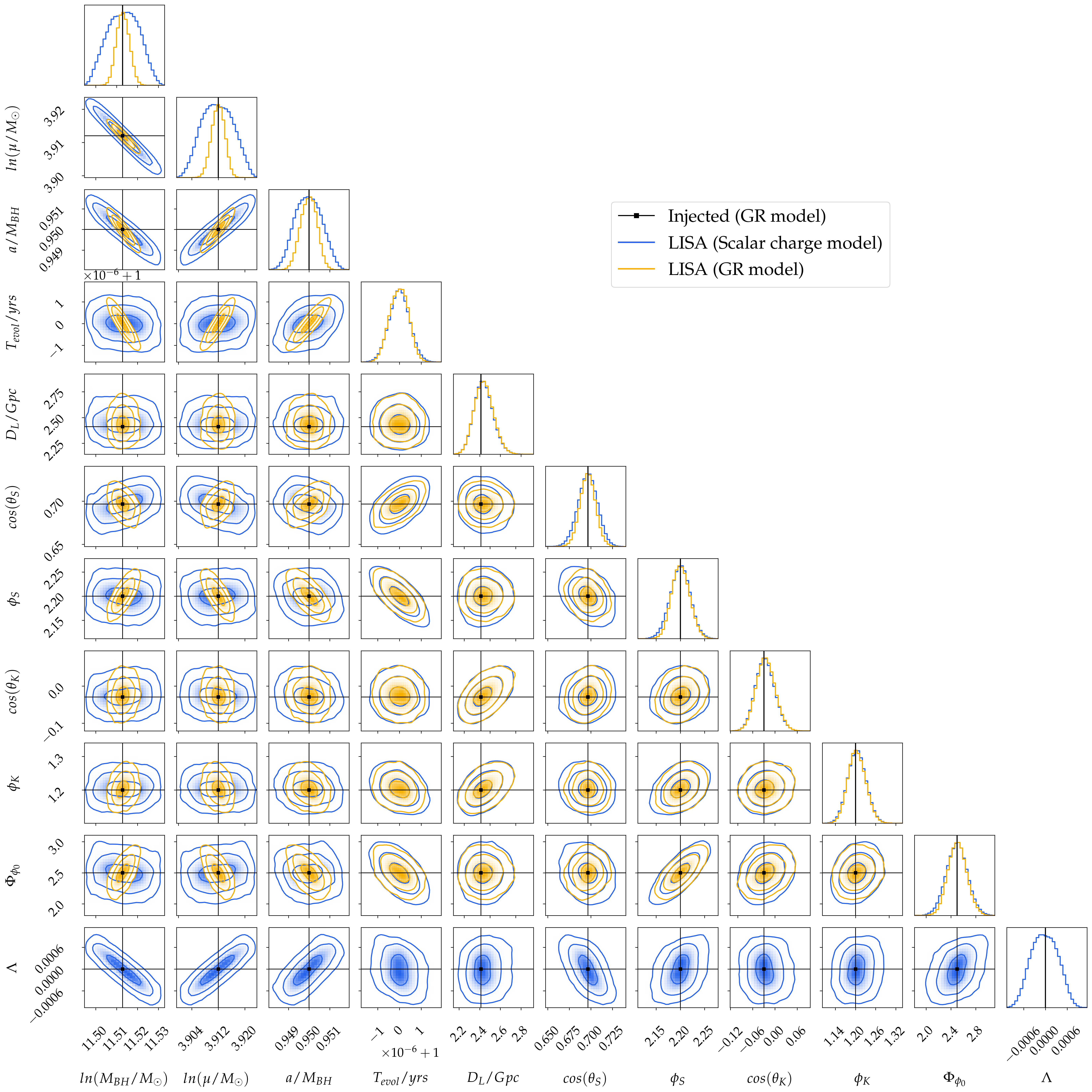}
    \caption{
    Full posterior distributions of the sampled
parameters for the GR and scalar charge
recoveries of the
$(M_{\rm BH},\mu)=(10^5,50)\,M_\odot$
binary, with primary BH spin
$a/M_{\rm BH}=0.95$, observed by LISA over one year of the
earlier inspiral. The additional parameter $\Lambda=d^2$
is sampled only in the scalar charge recovery.
The injected signal is generated within GR, with $d=0$,
and recovered using either a GR template (yellow)
or a scalar-charge template (blue).
The black lines indicate the injected parameter values.
The contours correspond to the $1\sigma$,
$2\sigma$, and $3\sigma$ equivalent
credible regions.
}\label{fig:corner_plot_comparison_all_LISA_vs_LISA_GR}
\end{figure*}

We consider the
$(M_{\rm BH},\mu)=(10^5,50)\,M_\odot$ binary
as a representative configuration.
Figure~\ref{fig:corner_plot_comparison_all_LISA_vs_LISA_GR}
compares the marginalized and joint posterior
distributions obtained with LISA alone, using
GR and beyond-GR recovery templates.

Allowing the scalar charge to vary also slightly affects
the estimation of the remaining binary parameters,
due to correlations between intrinsic and
extrinsic parameters.

\begin{figure*} 
    \centering
    \includegraphics[width=\textwidth]{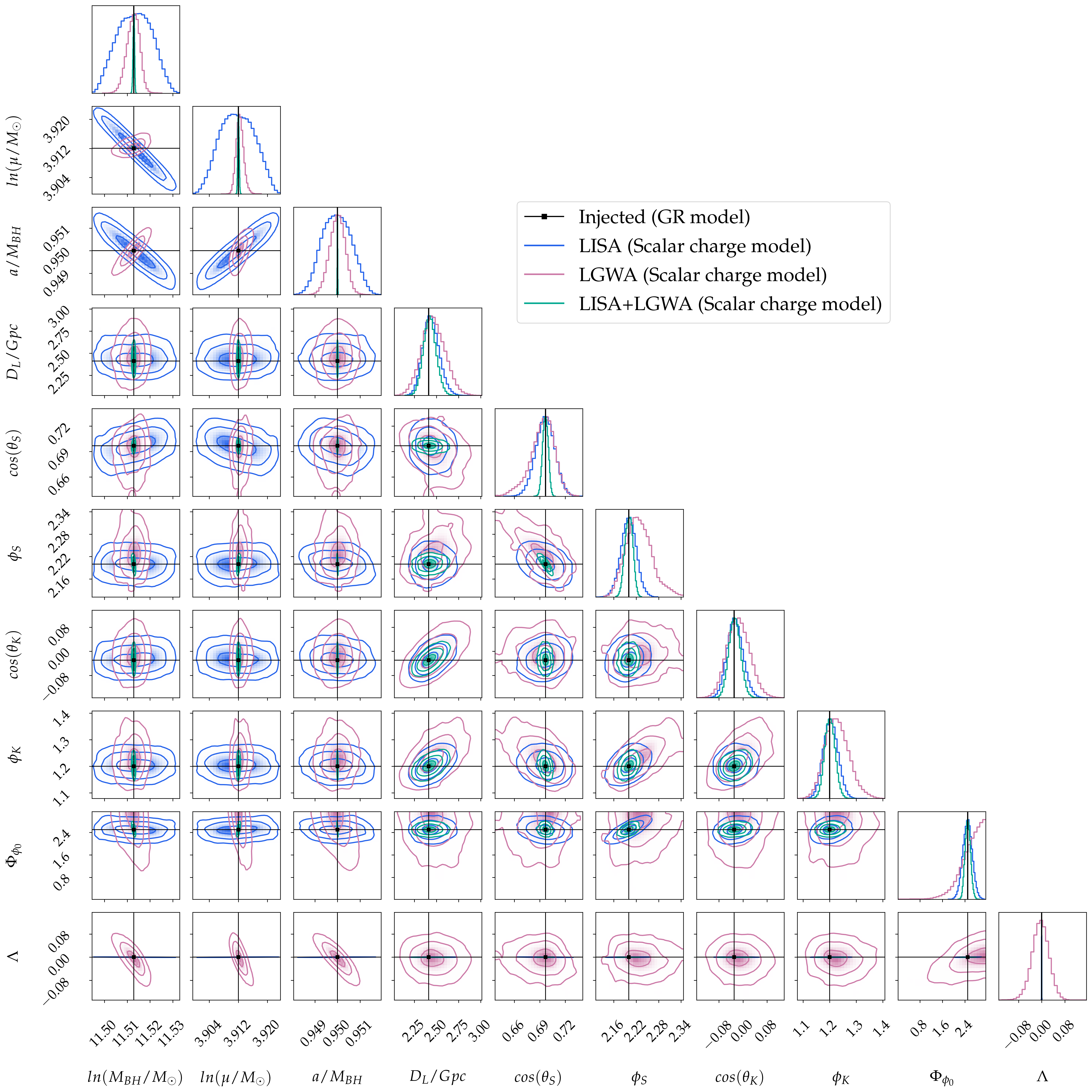}
    \caption{
Full posterior distributions of the sampled parameters
for the $(M_{\rm BH},\mu)=(10^5,50)\,M_\odot$
binary, with primary BH spin $a/M_{\rm BH}=0.95$.
The injected signal is generated within GR, with $d=0$,
and recovered using the scalar-charge model,
including the additional parameter $\Lambda=d^2$.
The LISA observation covers one year of
the earlier inspiral, while LGWA observes
the final day of evolution before the ISCO.
Blue, pink, and green distributions correspond to
LISA alone, LGWA alone, and their joint analysis,
respectively.
The black lines indicate the injected parameter values.
The contours correspond to the $1\sigma$,
$2\sigma$, and $3\sigma$ equivalent
credible regions.
}
    \label{fig:corner_plot_comparison_all_LISA_vs_LGWA_vs_LISA+LGWA}
\end{figure*}

We then compare the full posterior distributions
obtained with LISA, LGWA, and their combination,
using the beyond-GR recovery model.
The results are shown in
Fig.~\ref{fig:corner_plot_comparison_all_LISA_vs_LGWA_vs_LISA+LGWA}.
The widths and correlation structures of the
posteriors differ between the individual detectors,
for both intrinsic and extrinsic parameters,
reflecting the different portions of the binary
evolution probed by each observation.

\begin{figure*} 
    \centering
    \includegraphics[width=\textwidth]{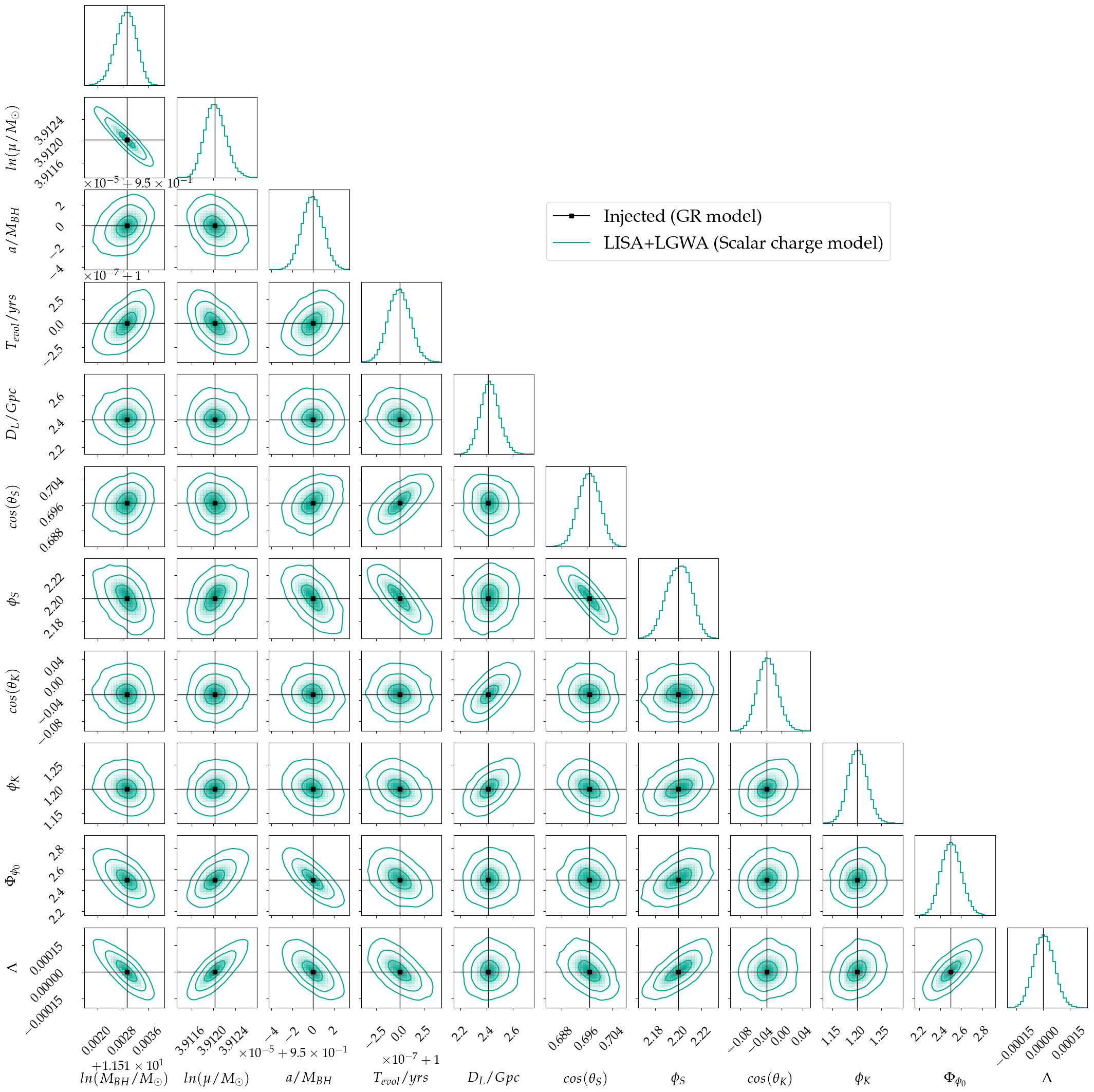}
    \caption{
    Full posterior distributions of the sampled
    parameters for the
    $(M_{\rm BH},\mu)=(10^5,50)\,M_\odot$
    binary, with primary BH spin
    $a/M_{\rm BH}=0.95$, obtained from
    the joint LISA and LGWA analysis.
    The LISA observation covers one year of
    the earlier inspiral, while LGWA observes
    the final day of evolution before the ISCO.
    The injected signal is generated within GR,
    with $d=0$, and recovered using the scalar-charge model, including the additional
    parameter $\Lambda=d^2$.
    The green distributions correspond to
    the joint LISA and LGWA analysis.
    The black lines indicate the injected
    parameter values.
    The contours correspond to the $1\sigma$,
    $2\sigma$, and $3\sigma$ equivalent
    credible regions.
    }
    \label{fig:corner_plot_all_M1e5_mu50_LISA_LGWA}
\end{figure*}

The joint posterior is also shown separately
in Fig.~\ref{fig:corner_plot_all_M1e5_mu50_LISA_LGWA},
on a scale that makes its internal structure
more visible.
The posterior is tightly localized around
the injected GR parameters, with correlations
between $\Lambda$ and the intrinsic parameters
still visible, although substantially reduced
compared to the LISA-only analysis.

The corner plots above refer to the
$(M_{\rm BH},\mu)=(10^5,50)\,M_\odot$ configuration
used as a representative example throughout
Sec.~\ref{sec:results}. To show how the same trends
extend across the complete set of binaries,
Table~\ref{tab:intrinsic_precision} summarizes
the measurement uncertainties of the intrinsic
parameters for all six configurations,
complementing the posterior distributions shown
in this Appendix.
For LISA, we report both GR and beyond-GR
recoveries, together with the beyond-GR results
obtained with LGWA alone and the joint
LISA--LGWA analysis.

\begin{table*}
\centering
\begin{tabular}{c c c c c c}
\toprule
\hline\hline
$(M_{\rm BH},\mu)\,[M_\odot]$
&
Observation (model)
&
$\sigma_{M_{\rm BH}}/M_{\rm BH}\,[\%]$
&
$\sigma_{\mu}/\mu\,[\%]$
&
$\sigma_{a/M_{\rm BH}}/(a/M_{\rm BH})\,[\%]$
&
$\sigma_{\Lambda}$
\\

\midrule
\hline\hline
\multirow{4}{*}{$(10^4,5)$}
& LISA (GR)
& $0.365$
& $0.239$
& $0.133$
& -- \\

& LISA (scalar)
& $0.564$
& $0.365$
& $0.317$
& $2.16\times10^{-4}$ \\

& LGWA (scalar)
& $0.0850$
& $0.0458$
& $0.00164$
& $4.51\times10^{-4}$ \\

& LISA+LGWA (scalar)
& $0.0124$
& $0.00785$
& $9.55\times10^{-4}$
& $3.20\times10^{-6}$ \\

\midrule
\hline
\multirow{4}{*}{$(10^4,50)$}
& LISA (GR)
& $0.685$
& $0.453$
& $0.340$
& -- \\

& LISA (scalar)
& $1.035$
& $0.678$
& $0.383$
& $6.95\times10^{-5}$ \\

& LGWA (scalar)
& $0.732$
& $0.435$
& $0.0266$
& $1.30\times10^{-3}$ \\

& LISA+LGWA (scalar)
& $0.0279$
& $0.0185$
& $0.00464$
& $3.89\times10^{-6}$ \\

\midrule
\hline
\multirow{4}{*}{$(5\times10^4,5)$}
& LISA (GR)
& $0.287$
& $0.185$
& $0.0419$
& -- \\

& LISA (scalar)
& $0.399$
& $0.250$
& $0.0477$
& $2.94\times10^{-4}$ \\

& LGWA (scalar)
& $0.0435$
& $0.0161$
& $0.00551$
& $5.03\times10^{-3}$ \\

& LISA+LGWA (scalar)
& $0.00538$
& $0.00298$
& $1.86\times10^{-4}$
& $1.49\times10^{-5}$ \\

\midrule
\hline
\multirow{4}{*}{$(5\times10^4,50)$}
& LISA (GR)
& $0.350$
& $0.227$
& $0.0756$
& -- \\

& LISA (scalar)
& $0.896$
& $0.571$
& $0.123$
& $2.37\times10^{-4}$ \\

& LGWA (scalar)
& $0.204$
& $0.0616$
& $0.0177$
& $7.28\times10^{-3}$ \\

& LISA+LGWA (scalar)
& $0.0384$
& $0.0234$
& $0.00138$
& $3.17\times10^{-5}$ \\

\midrule
\hline
\multirow{4}{*}{$(10^5,5)$}
& LISA (GR)
& $0.221$
& $0.140$
& $0.0207$
& -- \\

& LISA (scalar)
& $0.455$
& $0.278$
& $0.0286$
& $4.83\times10^{-4}$ \\

& LGWA (scalar)
& $0.101$
& $0.151$
& $0.0173$
& $3.57\times10^{-2}$ \\

& LISA+LGWA (scalar)
& $0.00514$
& $0.00223$
& $3.98\times10^{-4}$
& $5.16\times10^{-5}$ \\

\midrule
\hline
\multirow{4}{*}{$(10^5,50)$}
& LISA (GR)
& $0.273$
& $0.176$
& $0.0387$
& -- \\

& LISA (scalar)
& $0.714$
& $0.447$
& $0.0645$
& $3.51\times10^{-4}$ \\

& LGWA (scalar)
& $0.260$
& $0.0950$
& $0.0334$
& $2.68\times10^{-2}$ \\

& LISA+LGWA (scalar)
& $0.0309$
& $0.0181$
& $9.98\times10^{-4}$
& $5.35\times10^{-5}$ \\
\hline
\hline
\bottomrule
\end{tabular}
\caption{
Measurement uncertainties of the intrinsic binary
parameters for the six configurations considered
in this work.
For each system, we compare the GR recovery performed
with LISA with the scalar charge recoveries obtained
using LISA alone, LGWA alone, and their joint analysis.
The uncertainties on $M_{\rm BH}$, $\mu$, and
$a/M_{\rm BH}$ are reported as percentages of the
corresponding parameter values, while the uncertainty
on $\Lambda$ is reported as an absolute value.
Here, $\sigma_X$ denotes the standard deviation of
the marginalized posterior distribution of parameter $X$.
}
\label{tab:intrinsic_precision}

\end{table*}

\clearpage

\bibliography{references}

\end{document}